\documentclass[aps,prd,twocolumn,superscriptaddress,amsmath,amssymb,nofootinbib,bibnotes]{revtex4-2}
\usepackage{amsmath,amssymb}
\usepackage{graphicx}
\usepackage[utf8]{inputenc}
\usepackage{url}
\usepackage{hyperref}

\newcommand{\appsection}[1]{\subsection*{\texorpdfstring{\normalfont\normalsize\bfseries #1}{#1}}}
\newcommand{\nn}{\nonumber}

\begin{document}

\title{Watery Black Holes}

\author{Silvester G.A. Borsboom}

\email{silvester.borsboom@ru.nl}

\affiliation{Institute for Mathematics, Astrophysics and Particle Physics, and Radboud Center for Natural Philosophy, \\Radboud University, 6525 AJ Nijmegen, The Netherlands}

\author{Wan Cong}

\email{wan.cong@univie.ac.at}

\affiliation{University of Vienna, Faculty of Physics, Boltzmanngasse 5, A 1090 Vienna, Austria}

\author{David Kubiz\v n\'ak}

\email{david.kubiznak@matfyz.cuni.cz}

\affiliation{Institute of Theoretical Physics, Faculty of Mathematics and Physics,
Charles University, Prague, V Hole{\v s}ovi{\v c}k{\' a}ch 2, 180 00 Prague 8, Czech Republic}

\author{Robert B. Mann}

\email{rbmann@uwaterloo.ca}

\affiliation{Department of Physics and Astronomy, University of Waterloo, Waterloo, Ontario, N2L 3G1, Canada}

\author{Manus R. Visser}

\email{manus.visser@ru.nl}

\affiliation{Institute for Mathematics, Astrophysics and Particle Physics, and Radboud Center for Natural Philosophy, \\Radboud University, 6525 AJ Nijmegen, The Netherlands}

\date{\today}%

\begin{abstract}
We study $d$-dimensional Reissner-Nordstr\"om black holes in anti-de Sitter space, enclosed by a finite spherical cavity at fixed temperature, boundary
area, and electric potential. In $d=4$ and $5$, the quasi-local grand
canonical ensemble admits at most two black hole branches. For every
$d\ge6$, we show that suitable cavity data admit four distinct
spherical black hole solutions, two of which are locally
thermodynamically stable at fixed boundary area. In $d=6$, we
determine the coexistence phase diagram in temperature, boundary area and
electric potential. Three first-order coexistence surfaces separating
thermal AdS and the two stable black hole phases meet along a
line of triple points. The coexistence surface between the two black hole phases ends
along a line of critical points, which meets the triple line at a
critical endpoint. Near the triple point, the three phases in both fixed-potential
and fixed-area slices appear in the same cyclic order as solid, liquid and gas
in the phase diagram of water, although the coexistence curves have different slopes.
\end{abstract}

 \maketitle

\noindent \emph{Introduction.}
 Black holes in anti-de Sitter (AdS) space have a rich phase structure. Uncharged AdS black holes undergo a first-order Hawking-Page transition to thermal AdS~\cite{Hawking:1982dh,Witten:1998zw}. At fixed electric charge~$Q$, Reissner-Nordstr\"om (RN) AdS black holes can undergo a first-order transition between small and large black holes, giving a coexistence line in the phase diagram that ends at a critical point, similar to a van der Waals fluid~\cite{Chamblin:1999tk,Chamblin:1999hg}. At fixed electric potential~$\Phi$,   RN-AdS black holes with a boundary at infinity have at most two branches in any dimension. A phase transition, when present, is of the Hawking-Page type~\cite{Chamblin:1999tk,Chamblin:1999hg}. Black hole chemistry, in which the cosmological constant is a pressure \cite{Kastor:2009wy,Dolan:2011xt,Kubiznak:2012wp}, has uncovered many further phenomena \cite{Kubiznak:2016qmn,Mann:2025xrb}: reentrant transitions \cite{Altamirano:2013ane}, triple points \cite{Altamirano:2013uqa,Wei:2014hba,Frassino:2014pha}, and multicritical points \cite{Tavakoli:2022kmo} --
  see \cite{Ahmed:2023snm} and references therein for the holographic interpretation.
 Triple points have so far required more than one rotation parameter
\cite{Altamirano:2013uqa}, higher-curvature terms
\cite{Wei:2014hba,Frassino:2014pha,Hull:2021bry} or non-linear electrodynamics
\cite{Tavakoli:2022kmo}.

AdS already acts as a confining box, so one might expect a finite cavity to reproduce familiar AdS phase behaviour. Indeed, York found a Hawking-Page-like transition between a large, stable Schwarzschild black hole in a cavity and thermal flat space~\cite{york1986}. A finite, spherically symmetric cavity also introduces an independent thermodynamic pair: its area~$A$ and the conjugate surface pressure~$\sigma$~\cite{york1986,Braden:1990hw,BrownYork1993}. In a holographic description on the wall, these play the roles of thermodynamic volume~$V=A$ and pressure~$P=\sigma$~\cite{BorsboomVisser2026PressureVolume,McGough:2016lol,Zhang:2025dgm}. For charged black holes in a spherical cavity, there are three independent thermodynamic variables,   $(T, V,Q)$ in the canonical ensemble and $(T,V,\Phi)$ in the grand canonical ensemble,  specified as   \textit{boundary conditions} at the wall.
The grand canonical ensemble admits at most two black hole solutions in an asymptotically flat cavity, as shown in $d=4$ in~\cite{Braden:1990hw} and in general dimension in~\cite{FernandesLemos2023GrandCanonical}. The same bound holds for  grand canonical RN-AdS in a cavity in $d=4$~\cite{PecaLemos1999}. \ In an asymptotically flat cavity, the canonical ensemble can instead  admit three charged black hole branches. The two stable branches can coexist along a first-order transition line ending at a critical point, similar to  charged AdS black holes without a cavity~\cite{Carlip2003,Lundgren2008,FernandesLemos2025Canonical}. For other cavity systems, see~\cite{BrownMann1994,Akbar:2004ke,Simovic:2018tdy,Wang2020a}.

Here we show that a finite cavity qualitatively changes the   phase structure of   RN-AdS black holes in the grand canonical ensemble in $d=6$ and higher dimensions. For every $d\geq6$, there is a range of grand canonical boundary data for which  four distinct black hole solutions are present, two of which are locally thermodynamically stable. In $d=6$, we determine the coexistence diagram of the two stable black hole phases and thermal AdS. In the three-dimensional $(T,V,\Phi)$ phase diagram, the three first-order coexistence surfaces meet along a \textit{triple line}. The coexistence surface between the two black hole phases terminates along a \textit{critical line}, which meets the triple line at a \textit{critical endpoint}.
Suitable fixed-$\Phi$ and fixed-$V$ slices intersect both lines,
giving a triple point and a single critical point in each slice, similar to the solid-liquid-gas phase diagram of water.

To our knowledge, this is the first black hole phase diagram at fixed
cosmological constant to exhibit this solid-liquid-gas coexistence
pattern. The cyclic order of the phases around the triple point
and the ordering of their entropies match those of water, although
the control variables and coexistence slopes differ.
Some similarities
 occur in the extended thermodynamics of Lovelock black holes~\cite{Hull:2021bry}, but in our   work it arises in Einstein-Maxwell theory through the presence of a finite cavity.
Three-phase coexistence requires both a finite cavity and a negative cosmological constant. It disappears in the asymptotically flat limit and in the usual grand canonical ensemble at the AdS boundary.\\

\noindent \emph{Quasi-local thermodynamics of  RN-AdS black holes.}
We first collect the thermodynamic quantities for general spacetime dimensions $d>3$. The Euclidean RN-AdS metric is $ds^2=f dt^2+f^{-1}dr^2+r^2 d\Omega_{d-2}^2$, with
\begin{equation}\label{eq:f}
f(r)=1+\frac{r^2}{L^2}-\frac{m}{r^{d-3}}+\frac{q^2}{r^{2d-6}}
\end{equation}
and gauge potential  $A_t=(q/\lambda)\,(r_h^{3-d}-r^{3-d})$, where $\lambda^2=2(d-3)/(d-2)$, $L$ is the AdS length, and $r_h$ is the outer horizon radius, so that $m=r_h^{d-3}(1+r_h^2/L^2)+q^2/r_h^{d-3}$. The black hole is enclosed by a spherical boundary at $r=r_B>r_h$, on which we fix the proper temperature $T$, the area $\Omega_{d-2}r_B^{d-2}$, and the electric potential $\Phi$ measured in proper time. These Dirichlet data define the grand canonical ensemble \cite{Braden:1990hw,PecaLemos1999}. Its partition function is approximated by the on-shell Euclidean Einstein-Maxwell action with a negative cosmological constant and a Gibbons-Hawking-York boundary term. We subtract the action of thermal AdS with the same boundary data, so that empty AdS has zero energy~\cite{Witten:1998zw,Chamblin:1999tk}. Both thermal AdS and the black holes are enclosed by a cavity
with the same boundary data $(T,V,\Phi)$.
Background subtraction gives $I=W/T$ with free energy \begin{equation}
W=E-TS-\Phi Q\,.
\end{equation}
Regularity at the horizon sets $T=f'(r_h)/\big(4\pi\sqrt{f(r_B)}\big)$, the Tolman temperature, and the remaining quantities follow by differentiating $W$, or equivalently from York's reduced action \cite{york1986,Braden:1990hw}. The corresponding four-dimensional reduced action, with the same AdS subtraction, is given in~\cite{PecaLemos1999}. One then finds
\begin{align}
E&=\frac{(d-2)\Omega_{d-2}r_B^{d-3}}{8\pi G}\Big(\sqrt{1+r_B^2/L^2}-\sqrt{f(r_B)}\Big)\,,\label{eq:E}\\
T&=\frac{d-3}{4\pi r_h\sqrt{f(r_B)}}\bigg(1+\frac{d-1}{d-3}\frac{r_h^2}{L^2}-\frac{q^2}{r_h^{2d-6}}\bigg)\,,\label{eq:T}\\
\Phi&=\frac{q}{\lambda\sqrt{f(r_B)}}\bigg(\frac{1}{r_h^{d-3}}-\frac{1}{r_B^{d-3}}\bigg)\,,\;\;
Q=\frac{(d-2)\Omega_{d-2}}{8\pi G}\,\lambda q\,,\label{eq:PhiQ}\\
S&=\frac{\Omega_{d-2}r_h^{d-2}}{4G},\qquad V=\Omega_{d-2}r_B^{d-2}\,,\label{eq:SV}\\
P&=\frac{1}{8\pi G r_B}\bigg[\frac{d-3+(d-2)r_B^2/L^2-\frac{d-3}{2}m\,r_B^{3-d}}{\sqrt{f(r_B)}}\nn\\
&\qquad\qquad\quad-\frac{d-3+(d-2)r_B^2/L^2}{\sqrt{1+r_B^2/L^2}}\bigg]\,.\label{eq:P}
\end{align}
Here $E$ is the Brown-York energy \cite{BrownYork1993}, $T$ the Tolman temperature, and $P$ the surface pressure conjugate to the boundary area. We interpret the area and $P$ as the volume $V$ and pressure of a putative dual system \cite{BorsboomVisser2026PressureVolume}. They satisfy the first law, expressed   in terms of the   free energy:
\begin{equation}
dW=-SdT-PdV-Qd\Phi \,. \label{eq:firstlawW}
\end{equation}
Equations \eqref{eq:E}-\eqref{eq:P} reduce to those of \cite{Braden:1990hw,FernandesLemos2023GrandCanonical}   for $L\to\infty$, up to the normalization of the Maxwell field, and of \cite{BrownMann1994,BorsboomVisser2026PressureVolume} for $q=0$.
We now set $d=6$, where $\lambda^2=3/2$ and $\Omega_4=8\pi^2/3$, and keep $G$ and $L$ fixed. We take $\Phi\ge0$, and non-negative temperature   requires $\Phi^2<2/3$.\\

\begin{figure*}[t]
\centering
\includegraphics[width=0.95\textwidth]{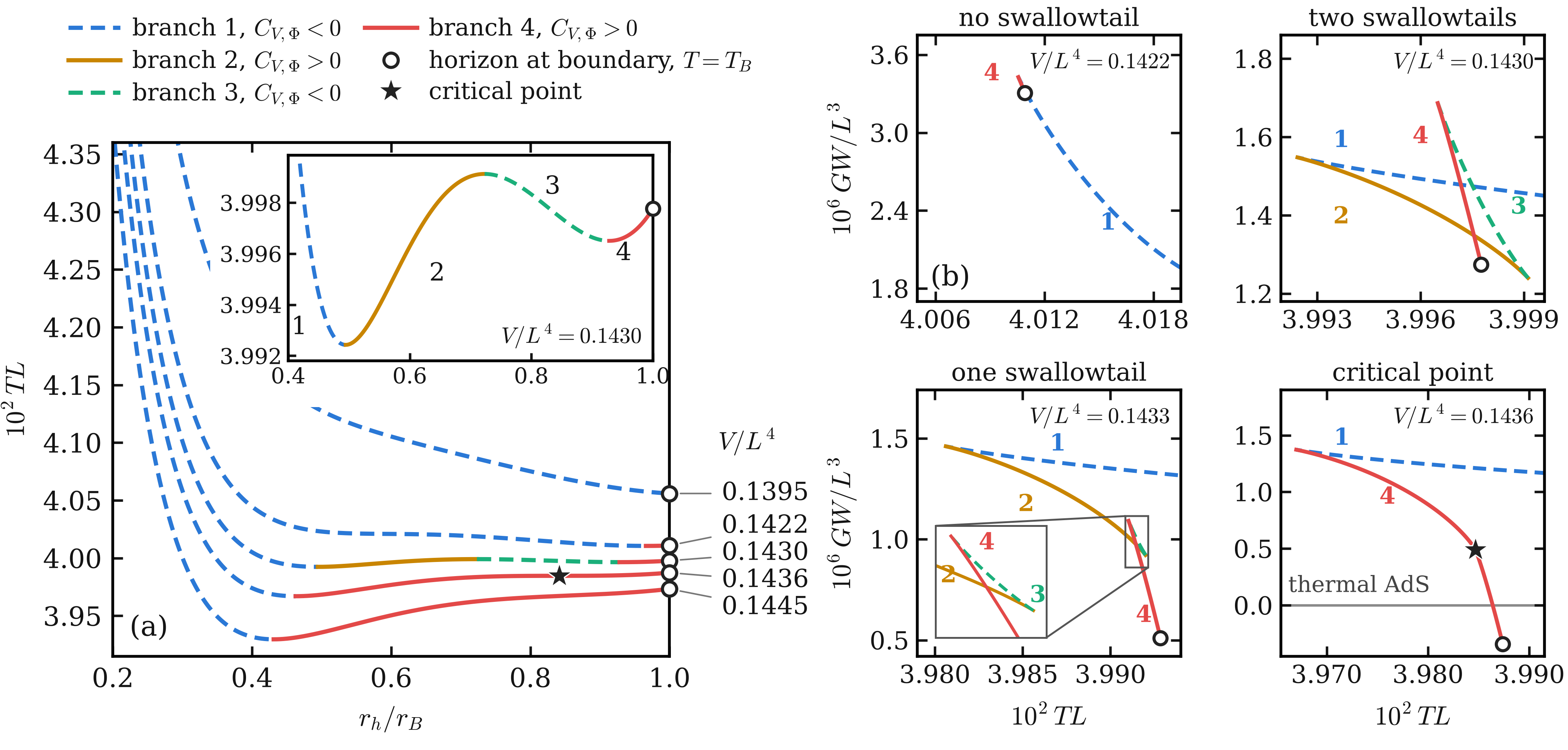}
\caption{{\bf Branch structure} in $d=6$ at fixed $\Phi^2=37/60$ and increasing $V$.
(a) {\em Temperature versus horizon radius}. From top to bottom, the curves
have one, two, four, two (critical) and two branches; the inset enlarges
the four-branch curve and labels its branches.
(b) {\em Grand potential versus temperature} for selected volumes.
Two overlapping swallowtails contain crossings of branches~1 and~3,
and branches~2 and~4, respectively. As $V$ increases, the inverted
swallowtail disappears, leaving the branch~2-4 swallowtail
(enlarged in the inset), which then shrinks to a critical point.
Thermal AdS has $W=0$. The critical point lies above thermal AdS
here, but below it at larger $\Phi$.}
\label{fig:branches}
\end{figure*}

\noindent \emph{Branch structure.}
For prescribed wall data $(T_0,V,\Phi)$, the cavity radius $r_B$
is fixed by $V$, and each admissible solution of
$T(r_h,r_B,\Phi)=T_0$ with $0<r_h<r_B$ corresponds to a black hole
in thermal equilibrium with the wall. The charge parameter is
fixed by the boundary potential $\Phi$: solving Eq.~\eqref{eq:PhiQ} in
$d=6$ gives
\begin{equation}\label{eq:q}
q^2=\frac{3\Phi^2}{2}\,\frac{r_h^6r_B^3\,\big[r_B^3\big(1+\tfrac{r_B^2}{L^2}\big)-r_h^3\big(1+\tfrac{r_h^2}{L^2}\big)\big]}{(r_B^3-r_h^3)\big[r_B^3-\big(1-\tfrac32\Phi^2\big)r_h^3\big]}\,.
\end{equation}
Substituting this into \eqref{eq:T} gives the temperature as a function of $r_h$ at fixed $(V,\Phi)$ (see  Appendix~\ref{app:temp} for a derivation):
\begin{equation}\label{eq:TPhi}
T=\frac{\big(1-\tfrac32\Phi^2\big)\big(3+\tfrac{5r_h^2}{L^2}\big)-\tfrac32\Phi^2\,\tfrac{r_B^2}{L^2}\,\chi}{4\pi r_h\big(\sqrt{f(r_B)}+\lambda\Phi\,q/r_B^3\big)}\,,
\end{equation}
with $q$ given by \eqref{eq:q}, and
\begin{equation}\label{eq:chi}
\chi:=\frac{r_B\,(3r_B^3+6r_B^2r_h+4r_Br_h^2+2r_h^3)}{(r_B^2+r_Br_h+r_h^2)^2}\,.
\end{equation}
A \textit{branch} is a monotonic piece of $T(r_h)$. It is thermally stable where $T$ increases with $r_h$, since the heat capacity $C_{V,\Phi}=T(\partial S/\partial T)_{V,\Phi}$ has the same sign as $(\partial T/\partial r_h)_{V,\Phi}$. Below, derivatives with respect to $r_h$ are taken at fixed $(V,\Phi)$.

 Fig.~\ref{fig:branches} (a) shows how the temperature varies with $r_h/r_B$ for a given $\Phi$ and various $V$.   First, we notice from the diagram that each curve ends at a right endpoint denoted by an open circle. These points correspond to the limit $r_h\to r_B$. In this limit, the temperature reaches the finite limiting temperature
\begin{equation}\label{eq:TB}
T_B=\frac{6-9\Phi^2+10\,(1-2\Phi^2)\,r_B^2/L^2}{4\sqrt2\,\pi\,\Phi\, r_B\sqrt{3+5r_B^2/L^2}}\,,
\end{equation}
whereas $T_B=\infty$ for uncharged black holes.
This finite limit arises at a fixed nonzero boundary potential.
As $r_h\to r_B$, the charge approaches its extremal bound, while both
the Hawking temperature $f'(r_h)/(4\pi)$ and the redshift factor
$\sqrt{f(r_B)}$ vanish. Their ratio nevertheless approaches the
generally nonzero wall temperature $T_B$.

A second point of relevance to the phase structure is the number of turning points that the curves have. The turning points can be classified without solving $\partial T/\partial r_h=0$. Differentiating \eqref{eq:TPhi} twice, one finds that at any turning point, $\partial^2T/\partial r_h^2$ has the sign of
\begin{equation}\label{eq:tpp}
5\,(2-3\Phi^2)+\frac{40\pi^2L^2r_h^3}{r_B^3}\,T^2-\frac{3\Phi^2}{2}\,r_B^2\frac{\partial^2\chi}{\partial r_h^2}\,.
\end{equation}
The first two terms are positive. In $d=4$ and $5$, the analogue of $\chi$ is $1+2r_h/r_B$ and $2$, respectively, so the last term is absent, and every turning point is a minimum. One then finds  at most two branches \cite{PecaLemos1999}. The same conclusion holds in the asymptotically flat limit in all~$d$~\cite{Braden:1990hw,FernandesLemos2023GrandCanonical}:
dividing the general-$d$ form \eqref{eq:tppgen} of \eqref{eq:tpp} by $L^2$ and
 taking $L\to\infty$ leaves only the term proportional to $T^2$. So in this case,
 every positive-temperature turning point is a minimum. Appendix~\ref{app:four} establishes the possibility of four branches for every $d\ge6$ and finite $L$.

In $d=6$, more than two branches are possible only for
$16/27<\Phi^2<2/3$ (Appendix~\ref{app:d6}).
Figure~\ref{fig:branches}(a) shows how the branches change as $V$
increases at fixed $\Phi^2=37/60$. In the four-solution regime shown in Fig.~\ref{fig:branches}, the turning points form a minimum-maximum-minimum sequence. We number the branches by increasing $r_h$: branches 1 and 3 have $C_{V,\Phi}<0$, and branches 2 and 4 have $C_{V,\Phi}>0$.
 For small $V$, the temperature decreases monotonically from infinity to $T_B$, and branch 1 is the only one (upper blue-dashed curve in Fig.
\ref{fig:branches}(a)). Branch 4 then enters through the boundary: $T(r_h)$ develops a minimum at $r_h=r_B$, which moves inwards. This happens where $\partial T/\partial r_h =0$ at $r_h=r_B$, that is, on the curve
\begin{align}\label{eq:wall}
&5\,(200r_B^4+246r_B^2L^2+81L^4)\,\Phi^4+12\,(5r_B^2+3L^2)^2\nn\\
&\quad=36\,(5r_B^2+3L^2)(5r_B^2+4L^2)\,\Phi^2
\end{align}
in the $(V,\Phi)$ plane (see Appendix~\ref{app:d6} for the derivation). Next, a maximum and a minimum are created together in the interior, which gives branches 2 and 3, and hence, four branches. At a slightly larger volume, this maximum merges with the outer minimum at a critical point, where
\begin{equation}\label{eq:critcond}
\frac{\partial T}{\partial r_h}=\frac{\partial^2T}{\partial r_h^2}=0\,,
\qquad \frac{\partial^3T}{\partial r_h^3}>0\,.
\end{equation}
Branch~3 disappears there, and branches~2 and~4 merge into a
single stable branch (solid red part of the lowest curve in Fig.~\ref{fig:branches}(a)).

As $V$ increases further (not shown in Fig.~\ref{fig:branches})
until $r_B^2/L^2=2/(3\Phi^2)-1$, $T$ tends to zero as
$r_h\to0$, and branch~1 disappears. The temperature minimum
moves continuously to $T=0$ and $r_h=0$ at this threshold.
For larger $r_B$ at this potential, whenever positive-temperature
solutions exist, the stable merged branch is the only one and
begins at $T=0$ with a nonzero extremal horizon radius $r_h<r_B$.
Here the wall redshift remains nonzero, unlike the wall limit
$r_h\to r_B$, where both the Hawking temperature and the redshift
vanish, leaving a generally finite ratio $T_B$, Eq.~\eqref{eq:TB}.

The grand potential against temperature plot reflects this structure; see Fig.~\ref{fig:branches}(b). At fixed $V$ and $\Phi$, along a branch $dW=-SdT$. Thus, stable branches (solid lines) are concave, and every nondegenerate minimum or maximum of $T(r_h)$ is a cusp of $W(T)$.  With two branches, there is a single cusp and no swallowtail. With four branches, there are three cusps and up to two overlapping swallowtails. The first, formed by branches 1-2-3, is inverted and has a crossing between the unstable branches 1 and 3. The second, formed by branches 2-3-4, has a crossing between the stable branches 2 and 4. Only the latter can represent an equilibrium black hole phase transition, provided thermal AdS does not dominate.

The ordinary critical points at which branches~2 and~4 merge, defined
by~\eqref{eq:critcond}, trace a critical line in the $(V,\Phi)$ parameter space.
Its lower-$\Phi$ endpoint is a quartic stationary point of $T(r_h)$,
where the third derivative with respect to $r_h$ also vanishes and
the fourth is positive.  Appendix~\ref{app:d6} determines its coordinates exactly,
using Sturm's theorem to isolate the relevant polynomial root.
At the higher-$\Phi$ endpoint, the horizon approaches the cavity
wall, $r_h\to r_B$. This endpoint lies on the curve
\eqref{eq:wall} and is determined by
\begin{equation}\label{eq:D}
\begin{aligned}
&\Phi^2=\frac{2}{3}\left(1-\frac{r_B^2}{L^2}\right)\,,
\end{aligned}
\end{equation}
 with $r_B$ the unique positive  root of $250r_B^6+145r_B^4L^2+40r_B^2L^4=3L^6$(see Appendix~\ref{app:four}).\\

\noindent \emph{Phase structure and transitions.}
 At a given $(T,V,\Phi)$, the thermodynamically favoured phase is selected among the regular spherical black hole saddles and thermal AdS (for which $W=0$); that is, the phase with the lowest $W$ is selected.
At fixed $(V,\Phi)$, the first law gives $d(E-\Phi Q)=TdS$,
so two black holes $a$ and $b$ at the same temperature $T_0$ obey
\begin{equation}\label{eq:area}
W_b-W_a=\int_{S_a}^{S_b}[T(S)-T_0]dS ,
\end{equation}
which is Maxwell's equal-area rule in the $(S,T)$ plane.
Taking thermal AdS as the $S=0$ reference \textit{gives $W>0$ on
branch~1}, since $T(S)>T_0$ at smaller entropies.
 Similarly,\textit{ branch~3 has higher $W$ than
branches 2 and 4} whenever they coexist. The possible thermodynamically favoured phases are therefore thermal AdS, black holes on branch 2, or those on branch 4. Both black holes are locally stable against thermal and charge fluctuations since $C_{V,\Phi}>0$ and $(\partial \Phi / \partial Q)_{S,V}>0$
 (see Appendix~\ref{app:stability}).

\begin{figure}[t]
\centering
\includegraphics[width=0.9\columnwidth]{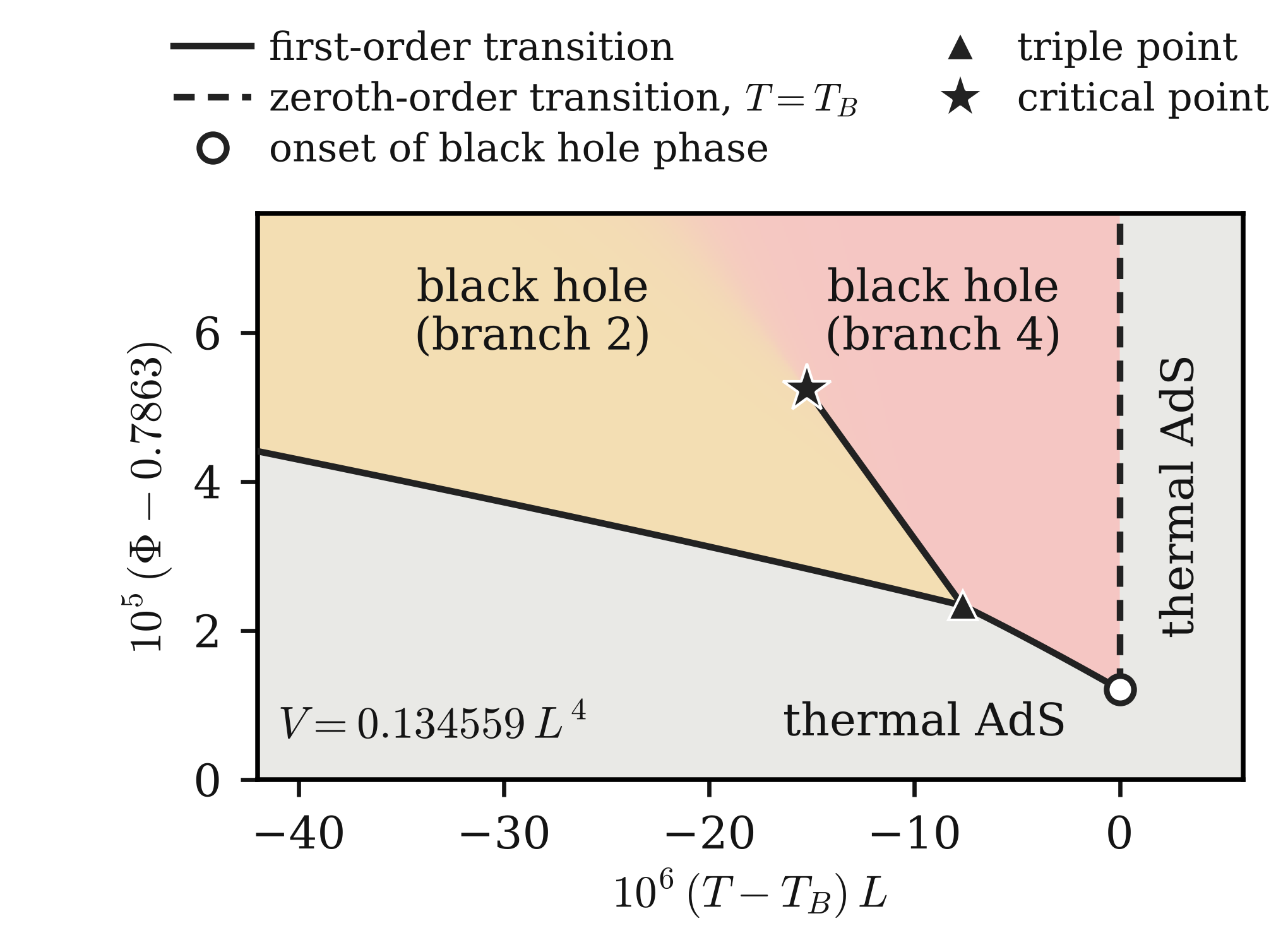}
\caption{{\bf Phase diagram} in $d=6$ at fixed $V$,
chosen to display all transitions. Temperature is measured relative to the wall limit $T_B(V,\Phi)$ of
Eq.~\eqref{eq:TB}. Solid lines denote first-order transitions;
the dashed line marks the zeroth-order transition at $T=T_B$.
Shading indicates $r_h/r_B$, with the colours of branches~2 and~4
merging beyond the critical point. The corresponding phase diagrams at fixed $\Phi$ are the slices
of Fig.~\ref{fig:3Dplot}.
}
\label{fig:phases}
\end{figure}

\begin{figure*}[t]
\centering
\includegraphics[width=0.95\textwidth]{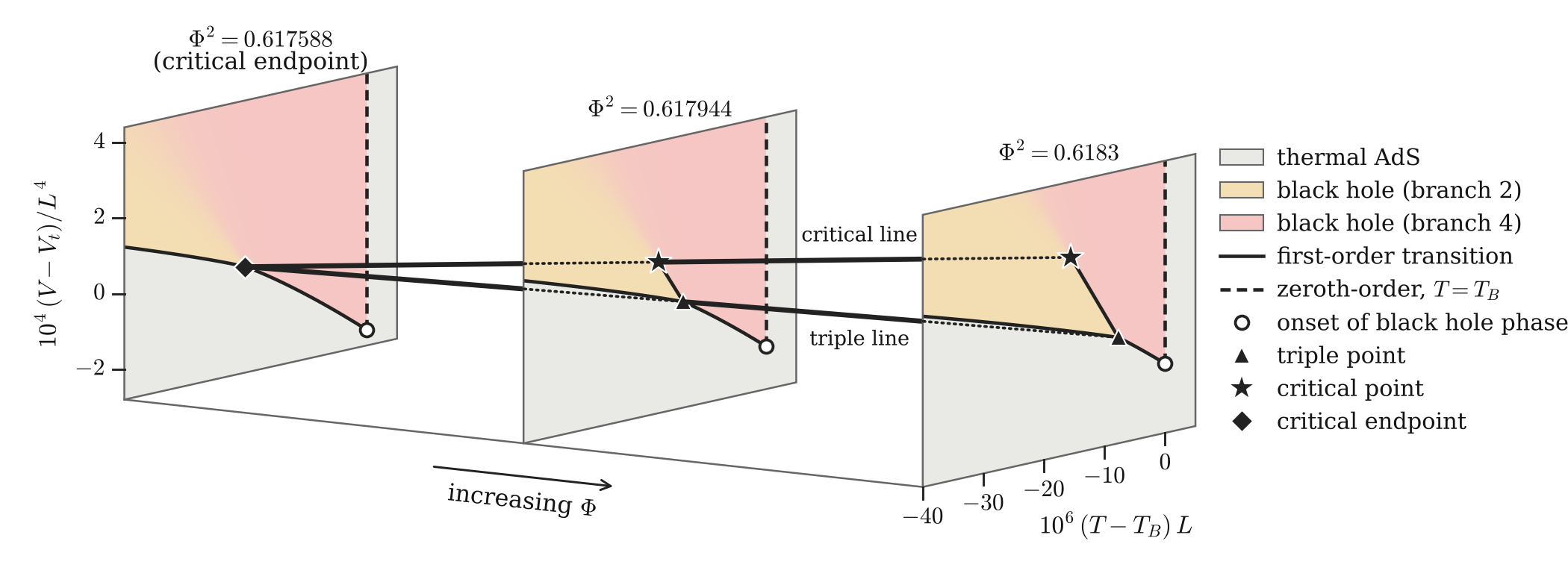}
\caption{{\bf Three fixed-potential slices} of the $d=6$ phase diagram,
at the critical endpoint and two higher potentials. Temperature is measured from
$T_B$ and volume from the triple-point value $V_t(\Phi)$.
The triple line (triangles) and critical line (stars) meet at the
critical endpoint (diamond) and separate as $\Phi$ increases.
Colours and line styles follow Fig.~\ref{fig:phases}. }
\label{fig:3Dplot}
\end{figure*}

 Pairwise coexistence occurs along first-order transition curves, which are sections of coexistence surfaces in the $(T,V,\Phi)$ space; Fig.~\ref{fig:3Dplot} shows three such sections. Thermal AdS and a black hole coexist  at $W=0$, giving a first-order transition of Hawking-Page type \cite{Kubiznak:2014zwa}. The black holes on branches~2 and~4 coexist when $W_2=W_4<0$, yielding another first-order transition. Such a transition between two black holes at fixed potential has no counterpart for RN-AdS with boundary at infinity~\cite{Chamblin:1999tk}. In  Fig.~\ref{fig:phases} this line of first-order transitions between branches 2 and 4 ends at the critical point \eqref{eq:critcond} marked by a star, beyond which the two phases are indistinguishable.
Its critical exponents, derived in Appendix~\ref{app:exponents}, take the mean-field values $\alpha=0$, $\beta=1/2$,
$\gamma=1$, $\delta=3$, as for the van der Waals fluid and for RN-AdS black holes at fixed charge~\cite{Kubiznak:2012wp}. When both grand potentials vanish, $W_2=W_4=0$, the two branches coexist with thermal AdS, corresponding to a triple point in Fig.~\ref{fig:phases}, marked by the black triangle.

 The open circles in Figs.~\ref{fig:phases} and~\ref{fig:3Dplot} mark the onset
of the black hole phase, where $W_4\to0$ as $r_h\to r_B$ at $T=T_B$. This wall onset appears in the equilibrium phase diagram only
if no other black hole has lower grand potential at $T_B$.
At larger $\Phi$, branch~2 can have $W_2(T_B)<0$ where
$W_4\to0$, so the circle is hidden by the preferred branch~2
phase. The boundary case $W_2(T_B)=0$ at this onset marks
the wall end of the triple line.

Figures~\ref{fig:phases} and~\ref{fig:3Dplot}
show reentrant behaviour for a range of
fixed $(V,\Phi)$. On heating, thermal AdS in the same cavity gives
way to a branch~4 black hole, either directly or via branch~2,
and becomes preferred again at $T=T_B$. This return occurs when
branch~4 terminates as its horizon approaches the cavity wall,
with a negative limiting grand potential. The minimum grand
potential among thermal AdS and regular spherical black holes
with $r_h<r_B$ therefore jumps from $W_4<0$ to the thermal AdS value $W=0$.
Within this restricted saddle set, the return is a zeroth-order
transition \cite{Altamirano:2013ane,gunasekaran2012}.

In the full $(T,V,\Phi)$ space, the triple points and critical
points each form a line, see Fig.~\ref{fig:3Dplot}. Along the critical line, branches~2 and~4
join into a single black hole solution. At lower $\Phi$, this
solution has $W>0$ and thermal AdS dominates, as in
Fig.~\ref{fig:branches}(b). The critical line enters the equilibrium
phase diagram at the critical endpoint (the diamond in Fig.~\ref{fig:3Dplot}), where the critical black
hole coexists with thermal AdS at $W=0$ and the triple line begins.
At higher $\Phi$, the critical black hole has $W<0$ and dominates.
The triple line, along which $W_2=W_4=0$, ends when the branch~4
horizon approaches the cavity wall, while the branch~2 horizon
remains inside. The critical line has a separate wall endpoint,
specified by Eq.~\eqref{eq:D}, where the merged black hole reaches
the wall with $W<0$.

\begin{figure}[t]
\centering
\includegraphics[width=0.8\columnwidth]{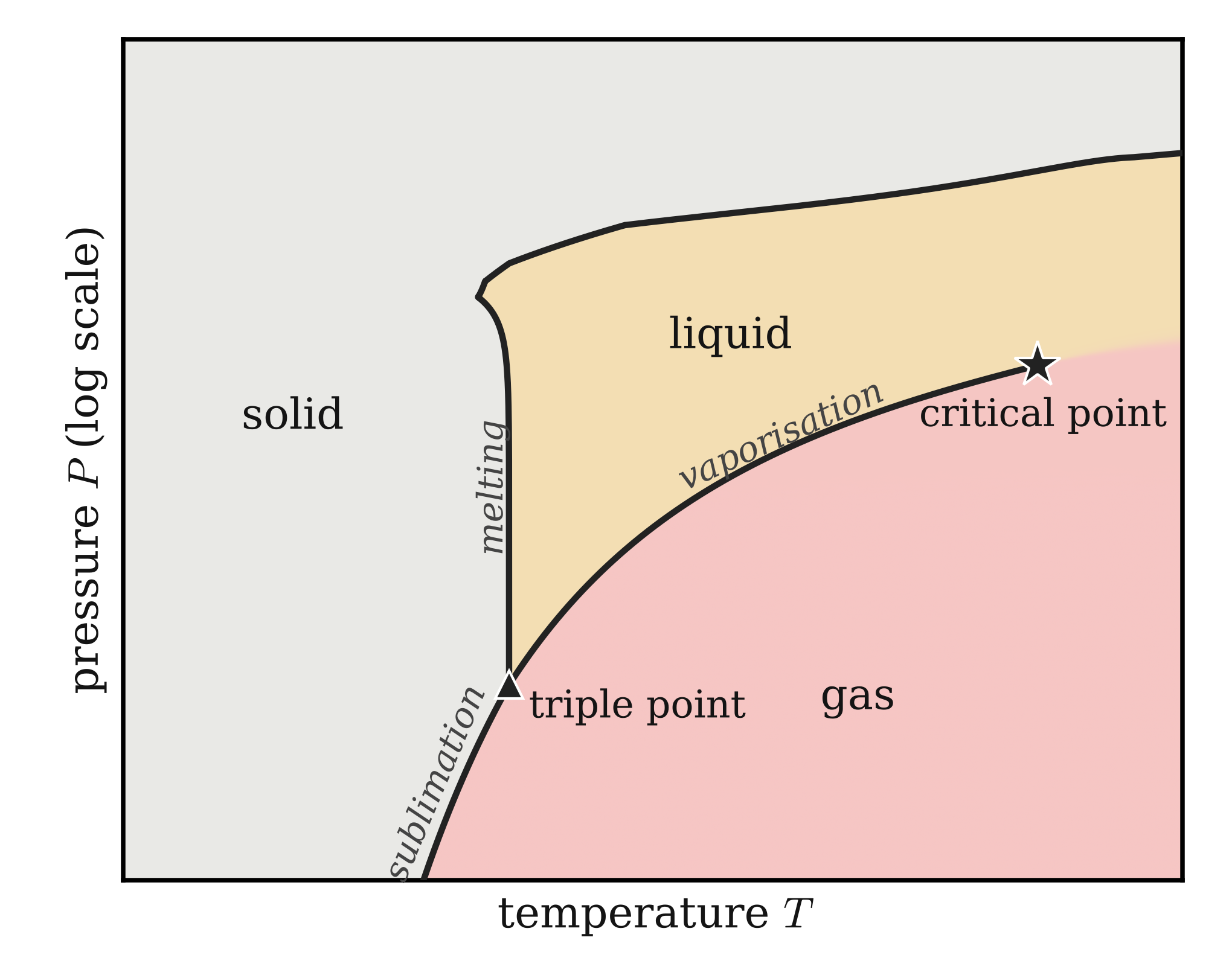}
\caption{{\bf Phase diagram of water}, with pressure on a logarithmic scale, from the sublimation and melting curves of~\cite{Wagner2011} and the vapour-pressure curve and fluid density of~\cite{WagnerPruss2002}. Colours and markers are as in Fig.~\ref{fig:phases}: the solid is shaded as thermal AdS, the liquid as   branch~2   and the gas as the branch~4 black hole. }
\label{fig:water}
\end{figure}

Around the triple point, the phases in
the right-hand slice of Fig.~\ref{fig:3Dplot} appear in the same cyclic order as in the
pressure-temperature phase diagram of water (Fig.~\ref{fig:water}),
with the $V$-axis in place of the pressure axis. The slopes of the
coexistence curves differ, as we show below. Thermal AdS corresponds to the solid, the branch-2 black hole to the liquid and the branch-4 black hole to the gas. At the triple point of water, the molar entropy increases from ice
to liquid water to vapour. The gravitational phases have the same
ordering, $S_{\rm AdS}=0<S_2<S_4$, since the branch~4 black hole has
a larger horizon area than the branch~2 black hole.

 The slopes of the coexistence curves follow from the Clapeyron equations obtained from \eqref{eq:firstlawW}
\begin{equation}\label{eq:clap}
\Big(\frac{dT}{dV}\Big)_{\Phi,\rm coex}=-\frac{\Delta P}{\Delta S}\,,\qquad
\Big(\frac{dT}{d\Phi}\Big)_{V,\rm coex}=-\frac{\Delta Q}{\Delta S}\,.
\end{equation}
All three transitions have latent heat $T\Delta S$. Near the triple
point, $S$, $P$, and $Q$ increase from thermal AdS to branch~2 to
branch~4 (Appendix~\ref{app:d6}). Equation~\eqref{eq:clap} therefore
gives negative slopes for all three coexistence curves in both
diagrams: $dT/dV<0$ at fixed $\Phi$ and $dT/d\Phi<0$ at fixed $V$.
Figures~\ref{fig:phases} and~\ref{fig:3Dplot} plot $T-T_B$, and by~\eqref{eq:TB} $T_B$
decreases with both $V$ and $\Phi$ where $T_B>0$ and $\Phi^2>1/2$.
The plotted slopes $d(T-T_B)/dV$ and $d(T-T_B)/d\Phi$ are therefore
smaller in magnitude than those in~\eqref{eq:clap}, but remain negative.
In the right-hand slice of Fig.~\ref{fig:3Dplot}, the critical point lies at larger $V$ and lower $T$ than the triple point. The two black hole phases thus become identical on cooling along their coexistence curve.
For water near its triple point, only the melting curve has a
negative slope; the sublimation and vaporisation curves have
positive slopes.

A critical line meeting a triple line also occurs in some binary
mixtures. A solvent and a solute can form two liquid phases with
different solute concentrations, both coexisting with a vapour
along the triple line. At the critical endpoint, the two liquids
become identical while remaining in coexistence with the vapour.
The solute chemical potential plays a role analogous to that of
the electric potential $\Phi$ in our phase diagram. At fixed $(T,V)$, increasing the electric potential $\Phi$ favours
the more highly charged black hole on branch~4 over branch~2, just
as increasing the chemical potential of a solute favours the
solute-rich phase.\\

\noindent \emph{Discussion.} Earlier solid-liquid-gas analogues involving three black hole
phases exhibit a triple point and two critical
points~\cite{Altamirano:2013uqa,Wei:2014hba,Frassino:2014pha}.
The slice in Fig.~\ref{fig:phases} and the two higher-potential slices in Fig.~\ref{fig:3Dplot} each contain a triple point
and a \emph{single} critical point, as in the usual phase diagram of water.
Coexistence of thermal AdS with two black hole phases also occurs
in the extended thermodynamics of Lovelock black
holes~\cite{Hull:2021bry}; here it arises in six-dimensional
Einstein-Maxwell theory at fixed cosmological constant.
The four-branch structure extends to every $d\ge6$, with two locally
stable black holes for suitable grand canonical boundary data.

 The four-branch region is narrow. In Fig.~\ref{fig:phases}, the triple and critical points are close in temperature. The coexistence diagram in higher dimensions remains to be determined. The Dirichlet problem for gravity with a finite boundary is not well posed in general \cite{anderson2008boundary,Witten:2018lgb,An:2021fcq}, and it would be interesting to repeat the analysis with conformal boundary conditions \cite{Anninos:2023epi,Banihashemi:2024yye}, and to find a microscopic account of the two black hole phases in a dual theory at finite cutoff \cite{McGough:2016lol,Zhang:2025dgm}.
\\

\noindent \emph{Acknowledgments.} SGAB and MRV are financially supported by the Spinoza Grant of the Dutch
Research Council (NWO), awarded to Klaas Landsman.
 DK is grateful for support from
the GA\v{C}R 27-26474S grant  of the Czech Science Foundation
and the Charles University Research Center Grant No.
UNCE24/SCI/016.
This work was supported in part by the Natural Sciences and Engineering Research Council of Canada (NSERC).
We made extensive use of Claude and ChatGPT   to assist with writing and editing,
calculations,  searches for black hole solution branches, and making plots.
We take full responsibility for the    content of the paper.

\bibliography{bibliography}

@article{Ahmed:2023snm,
    author = "Ahmed, Moaathe Belhaj and Cong, Wan and Kubiz{\v{n}}{\'a}k, David and Mann, Robert B. and Visser, Manus R.",
    title = "{Holographic Dual of Extended Black Hole Thermodynamics}",
    eprint = "2302.08163",
    archivePrefix = "arXiv",
    primaryClass = "hep-th",
    doi = "10.1103/PhysRevLett.130.181401",
    journal = "Phys. Rev. Lett.",
    volume = "130",
    number = "18",
    pages = "181401",
    year = "2023"
}

@article{Dolan:2011xt,
    author = "Dolan, Brian P.",
    title = "{Pressure and volume in the first law of black hole thermodynamics}",
    eprint = "1106.6260",
    archivePrefix = "arXiv",
    primaryClass = "gr-qc",
    doi = "10.1088/0264-9381/28/23/235017",
    journal = "Class. Quant. Grav.",
    volume = "28",
    pages = "235017",
    year = "2011"
}

@article{Hull:2021bry,
    author = "Hull, Brayden R. and Mann, Robert B.",
    title = "{Thermodynamics of exotic black holes in Lovelock gravity}",
    eprint = "2102.05282",
    archivePrefix = "arXiv",
    primaryClass = "gr-qc",
    doi = "10.1103/PhysRevD.104.084032",
    journal = "Phys. Rev. D",
    volume = "104",
    number = "8",
    pages = "084032",
    year = "2021"
}

@article{Hawking:1982dh,
    author = "Hawking, S. W. and Page, Don N.",
    title = "{Thermodynamics of Black Holes in anti-de Sitter Space}",
    reportNumber = "PRINT-83-0019 (CAMBRIDGE)",
    doi = "10.1007/BF01208266",
    journal = "Commun. Math. Phys.",
    volume = "87",
    pages = "577",
    year = "1983"
}

@article{Kubiznak:2014zwa,
    author = "Kubiz{\v{n}}{\'a}k, David and Mann, Robert B.",
    editor = "Dasgupta, Arundhati",
    title = "{Black hole chemistry}",
    eprint = "1404.2126",
    archivePrefix = "arXiv",
    primaryClass = "gr-qc",
    doi = "10.1139/cjp-2014-0465",
    journal = "Can. J. Phys.",
    volume = "93",
    number = "9",
    pages = "999--1002",
    year = "2015"
}

@article{Kubiznak:2012wp,
    author = "Kubiz{\v{n}}{\'a}k, David and Mann, Robert B.",
    title = "{P-V criticality of charged AdS black holes}",
    eprint = "1205.0559",
    archivePrefix = "arXiv",
    primaryClass = "hep-th",
    doi = "10.1007/JHEP07(2012)033",
    journal = "{JHEP}",
    volume = "07",
    pages = "033",
    year = "2012"
}

@article{Kubiznak:2016qmn,
    author = "Kubiz{\v{n}}{\'a}k, David and Mann, Robert B. and Teo, Mae",
    title = "{Black hole chemistry: thermodynamics with Lambda}",
    eprint = "1608.06147",
    archivePrefix = "arXiv",
    primaryClass = "hep-th",
    doi = "10.1088/1361-6382/aa5c69",
    journal = "Class. Quant. Grav.",
    volume = "34",
    number = "6",
    pages = "063001",
    year = "2017"
}

@article{Mann:2025xrb,
    author = "Mann, Robert B.",
    title = "{Black hole chemistry: The first 15 years}",
    eprint = "2508.01830",
    archivePrefix = "arXiv",
    primaryClass = "gr-qc",
    doi = "10.1142/S0218271825420015",
    journal = "Int. J. Mod. Phys. D",
    volume = "34",
    number = "09",
    pages = "2542001",
    year = "2025"
}

@article{Braden:1990hw,
    author = "Braden, Harry W. and Brown, J. David and Whiting, Bernard F. and York, Jr., James W.",
    title = "{Charged black hole in a grand canonical ensemble}",
    reportNumber = "PRINT-90-0461 (NORTH-CAROLINA)",
    doi = "10.1103/PhysRevD.42.3376",
    journal = "Phys. Rev. D",
    volume = "42",
    pages = "3376--3385",
    year = "1990"
}

@article{Banihashemi:2024yye,
    author = "Banihashemi, Batoul and Shaghoulian, Edgar and Shashi, Sanjit",
    title = "{Flat space gravity at finite cutoff}",
    eprint = "2409.07643",
    archivePrefix = "arXiv",
    primaryClass = "hep-th",
    doi = "10.1088/1361-6382/ada2d7",
    journal = "Class. Quant. Grav.",
    volume = "42",
    number = "3",
    pages = "035010",
    year = "2025"
}

@article{Witten:1998zw,
    author = "Witten, Edward",
    editor = "Bergstrom, L. and Lindstrom, U.",
    title = "{Anti-de Sitter space, thermal phase transition, and confinement in gauge theories}",
    eprint = "hep-th/9803131",
    archivePrefix = "arXiv",
    reportNumber = "IASSNS-HEP-98-21",
    doi = "10.4310/ATMP.1998.v2.n3.a3",
    journal = "Adv. Theor. Math. Phys.",
    volume = "2",
    pages = "505--532",
    year = "1998"
}

@article{Kastor:2009wy,
    author = "Kastor, David and Ray, Sourya and Traschen, Jennie",
    title = "{Enthalpy and the Mechanics of AdS Black Holes}",
    eprint = "0904.2765",
    archivePrefix = "arXiv",
    primaryClass = "hep-th",
    doi = "10.1088/0264-9381/26/19/195011",
    journal = "Class. Quant. Grav.",
    volume = "26",
    pages = "195011",
    year = "2009"
}

@article{york1986,
  author  = {York, Jr., James W.},
  title   = {{Black-hole thermodynamics and the Euclidean Einstein action}},
  journal = {Phys. Rev. D},
  volume  = {33},
  number  = {8},
  pages   = {2092--2099},
  year    = {1986},
  doi     = {10.1103/PhysRevD.33.2092}
}

@article{Anninos:2023epi,
    author = "Anninos, Dionysios and Galante, Dami{\'a}n A. and Maneerat, Chawakorn",
    title = "{Gravitational observatories}",
    eprint = "2310.08648",
    archivePrefix = "arXiv",
    primaryClass = "hep-th",
    doi = "10.1007/JHEP12(2023)024",
    journal = "{JHEP}",
    volume = "12",
    pages = "024",
    year = "2023"
}

@article{gunasekaran2012,
  author        = {Gunasekaran, Sharmila and Kubiz{\v{n}}{\'a}k, David and Mann, Robert B.},
  title         = {{Extended phase space thermodynamics for charged and rotating black holes and Born-Infeld vacuum polarization}},
  journal       = {{JHEP}},
  volume        = {11},
  pages         = {110},
  year          = {2012},
  doi           = {10.1007/JHEP11(2012)110},
  archivePrefix = {arXiv},
  eprint        = {1208.6251},
  primaryClass  = {hep-th}
}

@article{anderson2008boundary,
  author        = {Anderson, Michael T.},
  title         = {{On boundary value problems for Einstein metrics}},
  journal       = {Geom. Topol.},
  volume        = {12},
  number        = {4},
  pages         = {2009--2045},
  year          = {2008},
  doi           = {10.2140/gt.2008.12.2009},
  eprint        = {math/0612647},
  archivePrefix = {arXiv}
}

@article{An:2021fcq,
    author = "An, Zhongshan and Anderson, Michael T.",
    title = "{The initial boundary value problem and quasi-local Hamiltonians in General Relativity}",
    eprint = "2103.15673",
    archivePrefix = "arXiv",
    primaryClass = "gr-qc",
    doi = "10.1088/1361-6382/ac0a86",
    journal = "Class. Quant. Grav.",
    volume = "38",
    number = "15",
    pages = "154001",
    year = "2021"
}

@article{Witten:2018lgb,
    author = "Witten, Edward",
    title = "{A note on boundary conditions in Euclidean gravity}",
    eprint = "1805.11559",
    archivePrefix = "arXiv",
    primaryClass = "hep-th",
    doi = "10.1142/S0129055X21400043",
    journal = "Rev. Math. Phys.",
    volume = "33",
    number = "10",
    pages = "2140004",
    year = "2021"
}

@article{Wagner2011,
  author  = {Wagner, W. and Riethmann, T. and Feistel, R. and Harvey, A. H.},
  title   = {{New Equations for the Sublimation Pressure and Melting Pressure of H$_2$O Ice Ih}},
  journal = {J. Phys. Chem. Ref. Data},
  volume  = {40},
  number  = {4},
  pages   = {043103},
  year    = {2011},
  doi     = {10.1063/1.3657937}
}

@article{WagnerPruss2002,
  author  = {Wagner, W. and Pru{\ss}, A.},
  title   = {{The IAPWS Formulation 1995 for the Thermodynamic Properties of Ordinary Water Substance for General and Scientific Use}},
  journal = {J. Phys. Chem. Ref. Data},
  volume  = {31},
  number  = {2},
  pages   = {387},
  year    = {2002},
  doi     = {10.1063/1.1461829}
}

@article{Zhang:2025dgm,
    author = "Zhang, Ming and Tan, Wen-Di and Lu, Mengqi and Bhattacharya, Dyuman and Yang, Jiayue and Mann, Robert B.",
    title = "{Finite-cutoff holographic thermodynamics}",
    eprint = "2507.01010",
    archivePrefix = "arXiv",
    primaryClass = "hep-th",
    doi = "10.1103/f94c-37sk",
    journal = "Phys. Rev. Res.",
    volume = "8",
    number = "1",
    pages = "013208",
    year = "2026"
}

@article{McGough:2016lol,
    author = "McGough, Lauren and Mezei, M{\'a}rk and Verlinde, Herman",
    title = "{Moving the CFT into the bulk with $ T\overline{T} $}",
    eprint = "1611.03470",
    archivePrefix = "arXiv",
    primaryClass = "hep-th",
    doi = "10.1007/JHEP04(2018)010",
    journal = "{JHEP}",
    volume = "04",
    pages = "010",
    year = "2018"
}

@article{BrownYork1993,
  author        = {Brown, J. David and York, Jr., James W.},
  title         = {{Quasilocal energy and conserved charges derived from the gravitational action}},
  journal       = {Phys. Rev. D},
  volume        = {47},
  pages         = {1407--1419},
  year          = {1993},
  doi           = {10.1103/PhysRevD.47.1407},
  archivePrefix = {arXiv},
  eprint        = {gr-qc/9209012}
}

@article{Wang2020a,
  author        = {Wang, Peng and Wu, Houwen and Yang, Haitang and Yao, Feiyu},
  title         = {{Extended phase space thermodynamics for black holes in a cavity}},
  journal       = {{JHEP}},
  volume        = {09},
  pages         = {154},
  year          = {2020},
  doi           = {10.1007/JHEP09(2020)154},
  archivePrefix = {arXiv},
  eprint        = {2006.14349},
  primaryClass  = {gr-qc}
}

@article{Lundgren2008,
  author        = {Lundgren, Andrew P.},
  title         = {{Charged black hole in a canonical ensemble}},
  journal       = {Phys. Rev. D},
  volume        = {77},
  pages         = {044014},
  year          = {2008},
  doi           = {10.1103/PhysRevD.77.044014},
  archivePrefix = {arXiv},
  eprint        = {gr-qc/0612119}
}

@article{BrownMann1994,
  author        = {Brown, J. David and Creighton, Jolien D. E. and Mann, Robert B.},
  title         = {{Temperature, energy, and heat capacity of asymptotically anti-de Sitter black holes}},
  journal       = {Phys. Rev. D},
  volume        = {50},
  pages         = {6394--6403},
  year          = {1994},
  doi           = {10.1103/PhysRevD.50.6394},
  archivePrefix = {arXiv},
  eprint        = {gr-qc/9405007}
}

@article{Carlip2003,
  author        = {Carlip, S. and Vaidya, S.},
  title         = {{Phase transitions and critical behavior for charged black holes}},
  journal       = {Class. Quant. Grav.},
  volume        = {20},
  pages         = {3827--3838},
  year          = {2003},
  doi           = {10.1088/0264-9381/20/16/319},
  archivePrefix = {arXiv},
  eprint        = {gr-qc/0306054}
}

@article{PecaLemos1999,
  author        = {Pe{\c c}a, Claudia S. and Lemos, Jos{\'e} P. S.},
  title         = {{Thermodynamics of Reissner--Nordstr{\"o}m--anti-de Sitter black holes in the grand canonical ensemble}},
  journal       = {Phys. Rev. D},
  volume        = {59},
  pages         = {124007},
  year          = {1999},
  doi           = {10.1103/PhysRevD.59.124007},
  eprint        = {gr-qc/9805004},
  archivePrefix = {arXiv}
}

@article{Chamblin:1999tk,
    author = "Chamblin, Andrew and Emparan, Roberto and Johnson, Clifford V. and Myers, Robert C.",
    title = "{Charged AdS black holes and catastrophic holography}",
    eprint = "hep-th/9902170",
    archivePrefix = "arXiv",
    doi = "10.1103/PhysRevD.60.064018",
    journal = "Phys. Rev. D",
    volume = "60",
    pages = "064018",
    year = "1999"
}

@article{Chamblin:1999hg,
    author = "Chamblin, Andrew and Emparan, Roberto and Johnson, Clifford V. and Myers, Robert C.",
    title = "{Holography, thermodynamics and fluctuations of charged AdS black holes}",
    eprint = "hep-th/9904197",
    archivePrefix = "arXiv",
    doi = "10.1103/PhysRevD.60.104026",
    journal = "Phys. Rev. D",
    volume = "60",
    pages = "104026",
    year = "1999"
}

@article{Altamirano:2013ane,
    author = "Altamirano, Natacha and Kubiz{\v n}{\'a}k, David and Mann, Robert B.",
    title = "{Reentrant phase transitions in rotating anti-de Sitter black holes}",
    eprint = "1306.5756",
    archivePrefix = "arXiv",
    primaryClass = "hep-th",
    doi = "10.1103/PhysRevD.88.101502",
    journal = "Phys. Rev. D",
    volume = "88",
    number = "10",
    pages = "101502",
    year = "2013"
}

@article{Altamirano:2013uqa,
    author = "Altamirano, Natacha and Kubiz{\v n}{\'a}k, David and Mann, Robert B. and Sherkatghanad, Zeinab",
    title = "{Kerr-AdS analogue of triple point and solid/liquid/gas phase transition}",
    eprint = "1308.2672",
    archivePrefix = "arXiv",
    primaryClass = "hep-th",
    doi = "10.1088/0264-9381/31/4/042001",
    journal = "Class. Quant. Grav.",
    volume = "31",
    pages = "042001",
    year = "2014"
}

@article{Wei:2014hba,
    author = "Wei, Shao-Wen and Liu, Yu-Xiao",
    title = "{Triple points and phase diagrams in the extended phase space of charged Gauss-Bonnet black holes in AdS space}",
    eprint = "1402.2837",
    archivePrefix = "arXiv",
    primaryClass = "hep-th",
    doi = "10.1103/PhysRevD.90.044057",
    journal = "Phys. Rev. D",
    volume = "90",
    number = "4",
    pages = "044057",
    year = "2014"
}

@article{Frassino:2014pha,
    author = "Frassino, Antonia M. and Kubiz{\v n}{\'a}k, David and Mann, Robert B. and Simovic, Fil",
    title = "{Multiple reentrant phase transitions and triple points in Lovelock thermodynamics}",
    eprint = "1406.7015",
    archivePrefix = "arXiv",
    primaryClass = "hep-th",
    doi = "10.1007/JHEP09(2014)080",
    journal = "{JHEP}",
    volume = "09",
    pages = "080",
    year = "2014"
}

@article{Tavakoli:2022kmo,
    author = "Tavakoli, Masoumeh and Wu, Jerry and Mann, Robert B.",
    title = "{Multi-critical points in black hole phase transitions}",
    eprint = "2207.03505",
    archivePrefix = "arXiv",
    primaryClass = "hep-th",
    doi = "10.1007/JHEP12(2022)117",
    journal = "{JHEP}",
    volume = "12",
    pages = "117",
    year = "2022"
}

@article{Akbar:2004ke,
    author = "Akbar, M. M.",
    title = "{Schwarzschild-anti de Sitter within an isothermal cavity: Thermodynamics, phase transitions and the Dirichlet problem}",
    eprint = "hep-th/0401228",
    archivePrefix = "arXiv",
    doi = "10.1103/PhysRevD.82.064001",
    journal = "Phys. Rev. D",
    volume = "82",
    pages = "064001",
    year = "2010"
}

@article{Simovic:2018tdy,
    author = "Simovic, Fil and Mann, Robert B.",
    title = "{Critical phenomena of charged de Sitter black holes in cavities}",
    eprint = "1807.11875",
    archivePrefix = "arXiv",
    primaryClass = "gr-qc",
    doi = "10.1088/1361-6382/aaf445",
    journal = "Class. Quant. Grav.",
    volume = "36",
    number = "1",
    pages = "014002",
    year = "2019"
}

@article{FernandesLemos2023GrandCanonical,
  author        = {Fernandes, Tiago V. and Lemos, Jos{\'e} P. S.},
  title         = {{Grand canonical ensemble of a $d$-dimensional Reissner--Nordstr{\"o}m black hole in a cavity}},
  journal       = {Phys. Rev. D},
  volume        = {108},
  number        = {8},
  pages         = {084053},
  year          = {2023},
  doi           = {10.1103/PhysRevD.108.084053},
  eprint        = {2309.12388},
  archivePrefix = {arXiv},
  primaryClass  = {hep-th}
}

@article{FernandesLemos2025Canonical,
  author        = {Fernandes, Tiago V. and Lemos, Jos{\'e} P. S.},
  title         = {{Canonical ensemble of a $d$-dimensional Reissner--Nordstr{\"o}m black hole in a cavity}},
  journal       = {Phys. Rev. D},
  volume        = {111},
  number        = {10},
  pages         = {104027},
  year          = {2025},
  doi           = {10.1103/PhysRevD.111.104027},
  eprint        = {2504.15339},
  archivePrefix = {arXiv},
  primaryClass  = {hep-th}
}

@article{BorsboomVisser2026PressureVolume,
  author        = {Borsboom, Silvester G. A. and Visser, Manus R.},
  title         = {{Holographic pressure and volume for black holes}},
  journal       = {Class. Quant. Grav.},
  volume        = {43},
  number        = {9},
  pages         = {095018},
  year          = {2026},
  doi           = {10.1088/1361-6382/ae640f},
  eprint        = {2602.05130},
  archivePrefix = {arXiv},
  primaryClass  = {hep-th}
}

   \newpage

 \begin{widetext}
 \appendix

 \newpage

 {\begin{center}
     {\bf \Large Supplemental Material}
 \end{center}}

\section{Temperature at fixed potential in general dimensions}
 \label{app:temp}

\textit{Equation of state at fixed potential.}
For general $d$, solving \eqref{eq:PhiQ} for $q$ at fixed $\Phi$ gives
\begin{equation}\label{eq:den}
\sqrt{f(r_B)}+\frac{\lambda\Phi q}{r_B^{d-3}}=\sqrt{\bigg[1+\frac{r_B^{d-1}-r_h^{d-1}}{L^2\,(r_B^{d-3}-r_h^{d-3})}\bigg]\bigg[1-(1-\lambda^2\Phi^2)\frac{r_h^{d-3}}{r_B^{d-3}}\bigg]}\, .
\end{equation}
By \eqref{eq:E} and \eqref{eq:PhiQ},
\begin{equation}
E-\Phi Q=\frac{(d-2)\Omega_{d-2}r_B^{d-3}}{8\pi G}\left[\sqrt{1+\frac{r_B^2}{L^2}}-\left(\sqrt{f(r_B)}+\frac{\lambda\Phi q}{r_B^{d-3}}\right)\right],
\end{equation}
so the first law at fixed $(V,\Phi)$, i.e. $d(E-\Phi Q)=TdS$, gives
\begin{equation}\label{eq:wall-den-derivative}
\frac{\partial}{\partial r_h}\left(\sqrt{f(r_B)}+\frac{\lambda\Phi q}{r_B^{d-3}}\right)=-2\pi\left(\frac{r_h}{r_B}\right)^{d-3}T ,
\end{equation}
where we used $\partial S/\partial r_h=(d-2)\Omega_{d-2}r_h^{d-3}/(4G)$.
Differentiating \eqref{eq:den} then yields
\begin{equation}\label{eq:tgen}
T=\frac{(1-\lambda^2\Phi^2)\big[d-3+(d-1)\tfrac{r_h^2}{L^2}\big]-\lambda^2\Phi^2\,\tfrac{r_B^2}{L^2}\,\chi_d}{4\pi r_h\,\big(\sqrt{f(r_B)}+\lambda\Phi\,q/r_B^{d-3}\big)},\quad
\chi_d=\frac{d-3-(d-1)r_h^2/r_B^2+2(r_h/r_B)^{d-1}}{\big(1-(r_h/r_B)^{d-3}\big)^2}.
\end{equation}
For $d=6$ this is \eqref{eq:TPhi} with $\chi_6=\chi$, while
$\chi_4=1+2r_h/r_B$ and $\chi_5=2$. Non-extremal black holes have $r_h<r_B$ and a
positive numerator in \eqref{eq:tgen}. Its zeros are extremal horizons.

\textit{Classification of turning points.}
Multiplying $T$ in \eqref{eq:tgen} by its denominator, differentiating twice and
using \eqref{eq:wall-den-derivative}, one finds that at a turning point
$\partial^2T/\partial r_h^2$ has the sign of
\begin{equation}\label{eq:tppgen}
2(d-1)(1-\lambda^2\Phi^2)+8\pi^2(d-1)\frac{L^2r_h^{d-3}}{r_B^{d-3}}\,T^2-\lambda^2\Phi^2\,r_B^2\frac{\partial^2\chi_d}{\partial r_h^2},
\end{equation}
which reduces to \eqref{eq:tpp} for $d=6$.

\textit{Temperature at the cavity wall.}
For $\Phi>0$, the limit $r_h\to r_B$ gives
$\chi_d\to(d-1)/(d-3)$. Equations~\eqref{eq:den} and \eqref{eq:tgen} then yield
\begin{equation}\label{eq:general-wall}
T_B=\frac{(d-3)(1-\lambda^2\Phi^2)+(d-1)\frac{r_B^2}{L^2}
\left(1-\frac{d-2}{d-3}\lambda^2\Phi^2\right)}
{4\pi\lambda\Phi r_B\sqrt{1+\frac{d-1}{d-3}\frac{r_B^2}{L^2}}}\,,
\end{equation}
which reproduces \eqref{eq:TB} for $d=6$.

\textit{Removing the wall or the cosmological constant.}
To recover the grand canonical ensemble at the AdS boundary, take
$r_B\to\infty$ at fixed $r_h$ and $L$, rescaling the local temperature
and potential by $r_B/L$. Since $\sqrt{f(r_B)}\sim r_B/L$,
\eqref{eq:T} and \eqref{eq:PhiQ} give
\begin{equation}
\Phi_\infty=\frac{q}{\lambda r_h^{d-3}},\qquad
T_\infty=\frac{(d-3)(1-\lambda^2\Phi_\infty^2)+(d-1)r_h^2/L^2}{4\pi r_h}.
\end{equation}
At fixed $\Phi_\infty$ this is a sum of terms proportional to $1/r_h$
and $r_h$, with a positive coefficient of $r_h$. The only possible
turning point is a minimum. Thus at most one black hole branch is
locally stable. The same conclusion holds in the asymptotically flat
cavity, where dividing \eqref{eq:tppgen} by $L^2$ and taking $L\to\infty$
leaves a strictly positive term at every positive-temperature turning point.

\section{\texorpdfstring{Four solutions in every $d\geq 6$}{Four solutions in every d>=6}}
 \label{app:four}

For every $d\geq6$, we construct an open set of boundary data
$(T_0,V,\Phi)$ admitting four distinct black hole solutions.
We start from a triple zero of $T(r_h)-T_0$ at the cavity wall.
A suitable perturbation of the boundary data splits this zero into
three simple zeros inside the cavity. The small-horizon behaviour
of $T(r_h)$ then guarantees a fourth solution.

\textit{Conditions at the wall.}
Here $T_0$ is the imposed wall temperature. Let primes denote
derivatives with respect to $r_h$ at fixed $(V,\Phi)$, and let
$T'(r_B)$, $T''(r_B)$ and $T'''(r_B)$ be their limits as $r_h\to r_B$.
Such a triple zero requires the fixed temperature to equal the limiting
temperature $T_B$ of the black hole, $T_0=T_B$, together with
$T'(r_B)=T''(r_B)=0$.

To evaluate $T''$, we first rewrite  \eqref{eq:tgen} in the form
\begin{equation} \label{originalequation1}
(1-\lambda^2\Phi^2)
\left[d-3+(d-1)\frac{r_h^2}{L^2}\right]
-\lambda^2\Phi^2\frac{r_B^2}{L^2}\chi_d
=
4\pi r_h
\left(\sqrt{f(r_B)}+\frac{\lambda\Phi q}{r_B^{d-3}}\right)T.
\end{equation}
Differentiating with respect to $r_h$ and using
\eqref{eq:wall-den-derivative} gives
\begin{equation}
2(d-1)(1-\lambda^2\Phi^2)\frac{r_h}{L^2}
-\lambda^2\Phi^2\frac{r_B^2}{L^2}\chi_d'
=
4\pi\left(\sqrt{f(r_B)}
+\frac{\lambda\Phi q}{r_B^{d-3}}\right)(T+r_hT')
-8\pi^2r_h\left(\frac{r_h}{r_B}\right)^{d-3}T^2.
\end{equation}
We differentiate once more before imposing $T'=0$. Again using
\eqref{eq:wall-den-derivative}, this yields
\begin{equation} \label{secondderivativeeq}
\frac{2(d-1)(1-\lambda^2\Phi^2)}{L^2}
-\lambda^2\Phi^2\frac{r_B^2}{L^2}\chi_d''
=
4\pi r_h\left(\sqrt{f(r_B)}
+\frac{\lambda\Phi q}{r_B^{d-3}}\right)T''
-8\pi^2(d-1)\left(\frac{r_h}{r_B}\right)^{d-3}T^2,
\qquad T'=0.
\end{equation}
Here the coefficient $d-1$ is the sum of two contributions:
differentiating the bracket produces one, while differentiating
$r_h(r_h/r_B)^{d-3}$ produces $d-2$. All other terms containing
$T'$ vanish.

To eliminate $T^2$, we set $T'=0$ in the first derivative
equation, multiply it by $r_h$, and subtract it from the
original equation \eqref{originalequation1}. The terms containing the bracket then cancel,
leaving
\begin{equation}
8\pi^2r_h^2\left(\frac{r_h}{r_B}\right)^{d-3}T^2
=
(1-\lambda^2\Phi^2)
\left[d-3-(d-1)\frac{r_h^2}{L^2}\right]
-\lambda^2\Phi^2\frac{r_B^2}{L^2}
\left(\chi_d-r_h\chi_d'\right).
\end{equation}
Multiplying the second derivative equation \eqref{secondderivativeeq} by $r_h^2$ and
substituting this expression gives
\begin{equation}
4\pi r_h^3
\left(\sqrt{f(r_B)}+\frac{\lambda\Phi q}{r_B^{d-3}}\right)T''
=(d-3)(d-1)(1-\lambda^2\Phi^2)
\left(1-\frac{r_h^2}{L^2}\right)
-\lambda^2\Phi^2\frac{r_B^2}{L^2}
\left[r_h^2\chi_d''-(d-1)r_h\chi_d'+(d-1)\chi_d\right].
\end{equation}

To evaluate the right-hand side at the wall, the explicit
expression for $\chi_d$ in \eqref{eq:tgen} gives
\begin{equation}
\chi_d(r_B)=\frac{d-1}{d-3},\qquad
r_B\chi_d'(r_B)=-\frac{2(d-5)(d-1)}{3(d-3)},\qquad
r_B^2\chi_d''(r_B)=\frac{(d-5)(d-4)(d-1)}{3(d-3)}.
\end{equation}
These values imply
\begin{equation}
\left[
r_h^2\chi_d''-(d-1)r_h\chi_d'+(d-1)\chi_d
\right]_{r_h=r_B}
=(d-3)(d-1).
\end{equation}
Hence, when $T'(r_B)=0$, the right-hand side at the wall becomes
\begin{equation}
(d-3)(d-1)
\left[
(1-\lambda^2\Phi^2)\left(1-\frac{r_B^2}{L^2}\right)
-\lambda^2\Phi^2\frac{r_B^2}{L^2}
\right]
=(d-3)(d-1)
\left(1-\frac{r_B^2}{L^2}-\lambda^2\Phi^2\right).
\end{equation}
To evaluate the coefficient of $T''$ in the same limit, we use
\eqref{eq:den}. By l'H\^{o}pital's rule,
\begin{equation}
\lim_{r_h\to r_B}
\frac{r_B^{d-1}-r_h^{d-1}}{r_B^{d-3}-r_h^{d-3}}
=\frac{d-1}{d-3}\,r_B^2,
\end{equation}
while the second factor under the square root in \eqref{eq:den} tends to
$\lambda^2\Phi^2$. Thus, for $\Phi>0$,
\begin{equation}
\lim_{r_h\to r_B}
\left(\sqrt{f(r_B)}+\frac{\lambda\Phi q}{r_B^{d-3}}\right)
=\lambda\Phi
\sqrt{1+\frac{d-1}{d-3}\frac{r_B^2}{L^2}}.
\end{equation}
Substituting this limit into the coefficient above gives,
where $T'(r_B)=0$,
\begin{equation}\label{eq:T2wall}
4\pi r_B^3\,\lambda\Phi
\sqrt{1+\frac{d-1}{d-3}\frac{r_B^2}{L^2}}\;T''(r_B)
=(d-3)(d-1)
\left(1-\frac{r_B^2}{L^2}-\lambda^2\Phi^2\right).
\end{equation}
so $T''(r_B)$ vanishes there precisely on the curve
$\lambda^2\Phi^2=1-r_B^2/L^2$. In $d=6$, this is the curve
$\Phi^2=\tfrac23(1-r_B^2/L^2)$ of Eq.~\eqref{eq:D}, while $T'(r_B)=0$ is the
wall-entry curve \eqref{eq:wall}. Their intersection is the higher-$\Phi$ endpoint of the critical line.

\textit{Existence of the triple zero for every $d\geq6$.}
For general $d$, substituting $\lambda^2\Phi^2=1-r_B^2/L^2$ into
$T'(r_B)=0$ gives
\begin{equation}\label{eq:wallcubic}
0=2\Big(1-\frac{r_B^2}{L^2}\Big)\Big[d-3+(d-1)\frac{r_B^2}{L^2}\Big]\Big[(d-2)(d-1)\frac{r_B^2}{L^2}-(d-4)(d-5)\Big]
+3(d-2)^2\frac{r_B^2}{L^2}\Big[d-5+(d-1)\frac{r_B^2}{L^2}\Big]^2 .
\end{equation}
For $d\ge6$ this cubic in $r_B^2/L^2$ has a negative constant coefficient
and positive higher coefficients, and it is positive at $r_B=L$. It therefore has exactly one positive root, counted with multiplicity, so this root is simple in $r_B^2/L^2$ and lies in $0<r_B<L$. At this point $T'(r_B)=T''(r_B)=0$, and $T_B>0$ because the
numerator of \eqref{eq:tgen} at the wall reduces to
$(d-2)(d-3)^{-1}(r_B^2/L^2)\big[d-5+(d-1)r_B^2/L^2\big]$. At this point, where $T'(r_B)=T''(r_B)=0$, we differentiate
\eqref{eq:tgen} a third time before imposing these conditions.
Evaluating at the wall, using \eqref{eq:wall-den-derivative} and
$r_B^3\chi_d'''(r_B)=-(d-5)(d-4)(d-2)(d-1)/[15(d-3)]$,
then gives
\begin{equation}\label{eq:T3wall}
4\pi r_B^4\lambda\Phi\sqrt{1+\frac{d-1}{d-3}\frac{r_B^2}{L^2}}\,T'''(r_B)=8\pi^2(d-3)(d-1)\,(r_BT_B)^2+\frac{(d-5)(d-4)(d-2)(d-1)}{15(d-3)}\,\lambda^2\Phi^2\,\frac{r_B^2}{L^2}>0 ,
\end{equation}
so $T(r_h)-T_B$ has a triple zero at the wall. In $d=6$, \eqref{eq:wallcubic} becomes $250r_B^6+145r_B^4L^2+40r_B^2L^4=3L^6$, whose root fixes $r_B$, after which \eqref{eq:D} gives $\Phi$. For $d=4$ and $5$ the cubic has no root in $0<r_B<L$, and
no triple zero exists.

\textit{Three solutions near the wall.}
Away from $T'(r_B)=0$, the RHS of \eqref{eq:T2wall} acquires
an additional term proportional to $T'(r_B)$, namely the term in $T'$
dropped in its derivation. Since the root of \eqref{eq:wallcubic} is
simple, $T'(r_B)$ changes sign along the curve
$\lambda^2\Phi^2=1-r_B^2/L^2$ at this point, so the two curves
$T'(r_B)=0$ and $\lambda^2\Phi^2=1-r_B^2/L^2$ cross at an angle. Near the crossing, small changes of $V$ and $\Phi$ can
therefore give $T'(r_B)$ and $1-r_B^2/L^2-\lambda^2\Phi^2$, and hence by
\eqref{eq:T2wall} also $T'(r_B)$ and $T''(r_B)$, arbitrary small values
independently, while $T_0$ determines $T_B-T_0$.
By the inverse function theorem, the first three Taylor
coefficients, normalised by the nonzero cubic coefficient,
can therefore be prescribed independently near this point.
We choose them such that, to third order about $r_B$,
\begin{equation}
T(r_h)-T_0\simeq
\frac{T'''(r_B)}{6}
(r_h-r_B+\epsilon)(r_h-r_B+2\epsilon)(r_h-r_B+3\epsilon),
\end{equation}
with small $\epsilon>0$. Since the higher-order terms are smaller
by a factor of order $\epsilon$, $T(r_h)-T_0$ has simple zeros
near $r_h=r_B-3\epsilon$, $r_B-2\epsilon$ and $r_B-\epsilon$.
At each root of the cubic, differentiating the vanishing factor
leaves the product of the other two factors. In order of increasing
radius, these products are $2\epsilon^2$, $-\epsilon^2$ and
$2\epsilon^2$. Since $T'''(r_B)>0$, the derivative $T'(r_h)$ is positive,
negative and positive at the three roots, respectively,
in order of increasing $r_h$. Corrections to these slopes
at the nearby exact zeros are $O(\epsilon^3)$, so their signs
persist for sufficiently small $\epsilon>0$.

\textit{The fourth solution and local stability.}
 Immediately below the smallest of these three roots, $T<T_0$, whereas $T\to+\infty$ as $r_h\to0$, since the numerator of
\eqref{eq:tgen} tends to
$(d-3)\big[1-\lambda^2\Phi^2(1+r_B^2/L^2)\big]$, which is close to
$(d-3)r_B^4/L^4>0$. A fourth zero, at which $T$ decreases through $T_0$,
therefore lies at smaller $r_h$. After a small change of $T_0$ if
needed, all four zeros are simple and persist under small changes of the
boundary data, so four solutions occur on an open set. They alternate in
the sign of $T'$, as on branches 1 to 4 of the main text, and by
Appendix~\ref{app:stability} the two with $T'>0$ are locally stable.
 Numerically, we find no more than four solutions for $6\le d\le14$.

\section{\texorpdfstring{Structure and special points of the $d=6$ phase diagram}{Structure and special points of the d=6 phase diagram}}
\label{app:d6}
Throughout this appendix we set $d=6$, so that
$\lambda^2=3/2$ and $\Omega_4=8\pi^2/3$. Primes denote derivatives
with respect to $r_h$ at fixed $(V,\Phi)$.

Figure~\ref{fig:branches} shows how the number of black hole
solutions changes with the cavity volume. Figures~\ref{fig:phases}
and~\ref{fig:3Dplot} show which of these solutions minimise the grand
potential. The critical line extends beyond the equilibrium phase diagram.
It begins at a quartic stationary point with $W>0$ and enters the
equilibrium phase diagram at the critical endpoint, where $W=0$.
At larger potentials the critical black hole has $W<0$ and is
thermodynamically preferred.
Table~\ref{tab:points} lists the coordinates of the special points.

We denote the numerator of \eqref{eq:TPhi} by
\begin{equation}
N=\left(1-\frac32\Phi^2\right)\left(3+5\frac{r_h^2}{L^2}\right)
-\frac32\Phi^2\frac{r_B^2}{L^2}\chi .
\end{equation}
\appsection{Branch structure at fixed potential}
\textit{Necessary conditions for four branches.}
By
\eqref{eq:tpp}, the existence of a maximum of $T(r_h)$, needed for having more than two branches,
requires $\tfrac32\Phi^2r_B^2\,\partial^2\chi/\partial r_h^2>5(2-3\Phi^2)$.
Differentiating \eqref{eq:chi} twice gives
\begin{equation}
\chi''=\frac{2r_B(2r_h^5+8r_Br_h^4+20r_B^2r_h^3+22r_B^3r_h^2-2r_B^4r_h-5r_B^5)}
{(r_B^2+r_Br_h+r_h^2)^4}.
\end{equation}
To bound this from above, set $u=(r_B-r_h)/r_h>0$. Then
\begin{equation}
\begin{aligned}4(u^2+3u+3)^4\left(\frac54-r_B^2\chi''\right)
&=9(2-3u-10u^2)^2+9+33u^2+108u^3\\
&\quad{}+1251u^4
+2440u^5+1386u^6+396u^7+45u^8>0 .\end{aligned}
\end{equation}
Thus $r_B^2\chi''<5/4$ for all $0<r_h<r_B$, and the condition above
requires $5(2-3\Phi^2)<15\Phi^2/8$, or $\Phi^2>16/27$. Together with $\Phi^2<2/3$, this
confines the regime with more than two branches to $16/27<\Phi^2<2/3$.

\textit{Entry of branch~4 at the wall.}
The outer minimum first appears when $\partial T/\partial r_h$ vanishes at $r_h=r_B$. For $\Phi>0$, differentiating \eqref{eq:TPhi}
and using \eqref{eq:wall-den-derivative} gives the left-hand side of
\eqref{eq:wall} minus its right-hand side as
\begin{equation}
48\pi\Phi^2 L^4 r_B^2
\left(3+5\frac{r_B^2}{L^2}\right)
\lim_{r_h\to r_B}\left[
\left(\sqrt{f(r_B)}+\frac{\sqrt{3/2}\,\Phi q}{r_B^3}\right)
\left(\frac{\partial T}{\partial r_h}\right)_{V,\Phi}\right].
\end{equation}
The factor multiplying the wall derivative is positive.

\textit{Disappearance of branch~1.}
Branch~1 starts at
small horizons with
\begin{equation}\label{eq:small}
T\simeq\frac{3\,\big[2-3\Phi^2\big(1+r_B^2/L^2\big)\big]}{8\pi r_h\sqrt{1+r_B^2/L^2}} ,
\end{equation}
so it exists only for $r_B^2/L^2<2/(3\Phi^2)-1$. At this threshold the equation of state gives
$T\simeq5r_h/\big(4\pi L^2\sqrt{1+r_B^2/L^2}\big)$, which vanishes as
$r_h\to0$. We now show that only one increasing branch can survive
beyond this threshold on the slice of Fig.~\ref{fig:branches}, where $\Phi^2=37/60$.
For $r_B^2/L^2\geq3/37$,
\begin{equation}
r_h^2\frac{\partial}{\partial r_h}\left(\frac{N}{r_h}\right)
=\frac{3}{40}\left(37\frac{r_B^2}{L^2}-3\right)
+\frac38\frac{r_h^2}{L^2}
+\frac{37}{40}\frac{r_B^2}{L^2}(\chi-r_h\chi'-3) \geq \frac{3}{40}\left(37\frac{r_B^2}{L^2}-3\right)
+\frac{61}{360}\frac{r_h^2}{L^2}>0 .
\end{equation}
The inequality follows from
\begin{equation}
\frac{r_B^2}{r_h^2}(\chi-r_h\chi'-3)+\frac29
=\frac{u(162+675u+1071u^2+828u^3+315u^4+47u^5)}
{9(u^2+3u+3)^3}\geq0 .
\end{equation}
Thus $N/r_h$ increases, while the bracket in the denominator of
\eqref{eq:TPhi} decreases wherever $T>0$ by \eqref{eq:wall-den-derivative}.
For $r_B^2/L^2>3/37$, $N$ is negative at $r_h=0$. Hence in this regime, whenever positive-temperature
solutions exist, they form a single increasing branch starting
at a unique extremal horizon of nonzero radius.
At this $T=0$ endpoint, the wall redshift remains nonzero
because $r_h<r_B$, so the Hawking temperature also vanishes.
The horizon therefore satisfies $f(r_h)=f'(r_h)=0$:
it is a double root of the metric function, where the inner
and outer horizons coincide.

\textit{Extremal horizon at the wall.}
For $\Phi^2=37/60$, branch~1 disappears at $r_B^2/L^2=3/37$.
The extremal horizon subsequently reaches the wall at $r_B^2/L^2=27/140$,
where $T_B=0$ by \eqref{eq:TB}. Beyond this point the monotonicity of
$N/r_h$ excludes positive-temperature solutions.

\appsection{The critical line and its endpoints}
\textit{Stationary inflections.}
At $T'=T''=0$, the sign of $T'''$ distinguishes the two mergers in
Fig.~\ref{fig:branches}(a). For $T'''\ne0$, the leading term in $T'$
near the stationary radius is quadratic in the radial displacement
and has the sign of $T'''$. Thus $T'''>0$ corresponds to the merger
of the increasing branches~2 and~4, as in \eqref{eq:critcond},
whereas $T'''<0$ corresponds to the merger of the decreasing
branches~1 and~3. The two loci meet at the quartic stationary point, where
$T'=T''=T'''=0$ and $T^{(4)}>0$. Its location is determined
below in the subsubsection \emph{Lower end of the critical line} and listed
in Table~\ref{tab:points}. This point has $W>0$ and therefore
lies outside the equilibrium phase diagram.

\textit{Locating the critical line.}
We first solve $T'=T''=0$ by eliminating the cavity radius, leaving
a single equation for $r_h/r_B$ at fixed potential.
Differentiating \eqref{eq:TPhi} and using
\eqref{eq:wall-den-derivative} gives the first turning-point condition
\begin{equation}\label{eq:turn-rational}
0=4\pi r_h^2
\left(\sqrt{f(r_B)}+\frac{\sqrt{3/2}\,\Phi q}{r_B^3}\right)T' =r_hN'-N-
\frac{r_hN\,\partial_{r_h}
\left[\left(\sqrt{f(r_B)}+
\frac{\sqrt{3/2}\,\Phi q}{r_B^3}\right)^2\right]}
{2\left(\sqrt{f(r_B)}+
\frac{\sqrt{3/2}\,\Phi q}{r_B^3}\right)^2}\,.
\end{equation}
Using \eqref{eq:den} to evaluate the squared bracket, we can
write this turning-point condition without square roots. At $T'=T''=0$,
eliminating $T^2$ between the first two derivatives of $N$ gives
$r_h^2N''-5r_hN'+5N=0$. Hence
\begin{equation}\label{eq:critical-radius}
\frac{r_B^2}{L^2}=
\frac{15(1-\tfrac32\Phi^2)}
{15(1-\tfrac32\Phi^2)r_h^2/r_B^2+
\tfrac32\Phi^2(r_h^2\chi''-5r_h\chi'+5\chi)}\,.
\end{equation}

\phantomsection\label{derivation:critical-figure}For the critical point in the right-hand slice of Fig.~\ref{fig:3Dplot}, we set
$\Phi^2=0.6183$ and substitute \eqref{eq:critical-radius} into
\eqref{eq:turn-rational}. We select the root with $T'''>0$ and
$W<0$ and obtain $V_c$ and $T_c$ from \eqref{eq:SV} and \eqref{eq:TPhi}.

\textit{Lower end of the critical line.} \phantomsection\label{derivation:quartic}\ignorespaces
The additional condition $T'''=0$ selects the quartic stationary point.
A third differentiation at such a point gives
$4\pi r_h^2
\left(\sqrt{f(r_B)}+\frac{\sqrt{3/2}\,\Phi q}{r_B^3}\right)
T'''=r_hN'''-3N''$. Setting this expression to zero yields
\begin{equation}\label{eq:quartic-data}
\Phi_*^2=\frac{20}{30+r_B^2(3\chi''-r_h\chi''')}\,,\qquad
\frac{r_{B,*}^2}{L^2}
=\frac{r_B^2(3\chi''-r_h\chi''')}
{r_h^2(3\chi''-r_h\chi''')+2(r_h^2\chi''-5r_h\chi'+5\chi)}\,.
\end{equation}
Both right-hand sides depend only on $r_h/r_B$.
Substituting \eqref{eq:quartic-data} into \eqref{eq:turn-rational}
and clearing denominators leaves a polynomial of degree~23 after
removing factors with no zeros in $69/100<r_h/r_B<7/10$. This polynomial has exactly one real root
$r_{h,*}/r_{B,*}$ in this interval. Together with this isolating interval,
Eqs.~\eqref{eq:quartic-data}, \eqref{eq:SV} and \eqref{eq:TPhi}
determine the coordinates of the quartic stationary point exactly. At this root a fourth differentiation gives
\begin{equation}
4\pi r_h
\left(\sqrt{f(r_B)}+\frac{\sqrt{3/2}\,\Phi q}{r_B^3}\right)T^{(4)}
=N^{(4)}-\frac{2}{r_h}N''' =\frac32\Phi^2\frac{r_B^2}{L^2}
\left(\frac{2}{r_h}\chi'''-\chi^{(4)}\right)>0 .
\end{equation}
Indeed, the numerators of $\chi'''$ and $\chi^{(4)}$ have no zeros
in the isolating interval and have opposite signs there, with
$\chi'''>0$. The grand potential is positive at this point, so it lies
outside the equilibrium phase diagram.

\textit{Critical endpoint.} \phantomsection\label{derivation:critical-endpoint}\ignorespaces
Along the critical line, the sign of $W$ determines whether
the merged black hole or thermal AdS is preferred. The critical endpoint
is the solution of
\begin{equation}
T'=T''=0,\qquad T'''>0,\qquad W=0 .
\end{equation}
Here the critical black hole coexists with thermal AdS and the triple
line begins. For larger $\Phi$ the critical black hole has $W<0$.

\textit{Wall end of the critical line.} \phantomsection\label{derivation:critical-wall}\ignorespaces
The merged horizon reaches the wall as $r_h\to r_B$.
Appendix~\ref{app:four} solves $T'=T''=0$ in this limit, giving
\eqref{eq:D} and the unique positive root of the cubic following it.
Here $W<0$ and the two black hole radii coincide.

\appsection{Coexistence curves and the triple line}
\textit{Selection of the equilibrium phases.}
We evaluate $W=E-\Phi Q-TS$ using Appendix~\ref{app:temp}. For
Figs.~\ref{fig:phases} and~\ref{fig:3Dplot}, black hole coexistence
requires distinct radii on the two increasing branches with
$T_2=T_4$ and $W_2=W_4<0$. For coexistence with thermal AdS we solve
$W=0$ on a stable branch and check that the other black hole, when
present, has no lower grand potential.

\textit{Triple coexistence.} \phantomsection\label{derivation:triple-figure}\ignorespaces
Triple points satisfy
$T_2=T_4$ and $W_2=W_4=0$. Prescribing the positive gap
$r_{h,4}-r_{h,2}$ allows one to trace the triple line numerically
without converging to the coincident-radius solution.

\textit{Onset of the black hole phase.}
As $r_h\to r_B$,
$S\to V/4G$, $T\to T_B$ and the bracket in \eqref{eq:TPhi} tends to
$\Phi\sqrt{(3L^2+5r_B^2)/(2L^2)}$, so the grand potential of a black
hole reaching the wall vanishes on the curve
\begin{equation}\label{eq:onset}
8\sqrt2\,\Phi\sqrt{(L^2+r_B^2)(3L^2+5r_B^2)}=2\,(3L^2+5r_B^2)+5\Phi^2(3L^2+4r_B^2) .
\end{equation}
This is the onset of the black hole phase in Fig.~\ref{fig:phases}.

\textit{Wall end of the triple line.} \phantomsection\label{derivation:triple-wall}\ignorespaces
Only the branch~4 horizon reaches the wall here.
To find this endpoint, solve \eqref{eq:onset} together with
\begin{equation}
T_2=T_B,\qquad W_2=0,\qquad r_{h,2}<r_B .
\end{equation}
Branch~2 therefore remains distinct from the limiting branch~4 black hole.
The two wall endpoints are listed separately in Table~\ref{tab:points}.

\textit{Signs of the coexistence slopes.}
Equations~\eqref{eq:den} and \eqref{eq:E} give
\begin{equation}
E-\Phi Q=\frac{\Omega_4r_B^3}{2\pi G}
\left[
\sqrt{1+\frac{r_B^2}{L^2}}
-\sqrt{
\left(1+\frac{r_B^5-r_h^5}{L^2(r_B^3-r_h^3)}\right)
\left(1-\left(1-\frac32\Phi^2\right)\frac{r_h^3}{r_B^3}\right)
}\right].
\end{equation}
The first law gives $Q=-\partial_\Phi(E-\Phi Q)|_{S,V}$ and
$4VP=-r_B\partial_{r_B}(E-\Phi Q)|_{r_h,\Phi}$.
Under a common rescaling of $r_h$ and $r_B$ at fixed $(L,\Phi)$,
$1-(1-\frac32\Phi^2)r_h^3/r_B^3$ is invariant and
$(r_B^5-r_h^5)/[L^2(r_B^3-r_h^3)]$ scales quadratically. Using
$r_h\partial_{r_h}(E-\Phi Q)|_{V,\Phi}=4TS$, we therefore obtain
\begin{equation}
4VP=4TS-3(E-\Phi Q)-\frac{\Omega_4r_B^3}{2\pi G}\times\left[
\frac{r_B^2/L^2}{\sqrt{1+r_B^2/L^2}}
-\frac{r_B^5-r_h^5}{L^2(r_B^3-r_h^3)}
\sqrt{
\frac{1-\left(1-\frac32\Phi^2\right)r_h^3/r_B^3}
{1+\frac{r_B^5-r_h^5}{L^2(r_B^3-r_h^3)}}
}\right].
\end{equation}
Differentiating $E-\Phi Q$ with respect to $\Phi$ at fixed $(S,V)$ gives
\begin{equation}
Q=\frac{3\Omega_4 r_h^3\Phi}{4\pi G}
\sqrt{
\frac{1+\frac{r_B^5-r_h^5}{L^2(r_B^3-r_h^3)}}
{1-\left(1-\frac32\Phi^2\right)r_h^3/r_B^3}
},
\end{equation}
For the pressure, imposing $W=0$, equivalently
$E-\Phi Q=TS$, after differentiation gives
\begin{equation}
P\big|_{W=0}=\frac{1}{8\pi G r_B}
\left[
\frac{1}{\sqrt{1+r_B^2/L^2}}
-\sqrt{
\frac{1-\left(1-\frac32\Phi^2\right)r_h^3/r_B^3}
{1+\frac{r_B^5-r_h^5}{L^2(r_B^3-r_h^3)}}
}\right].
\end{equation}
At fixed $(V,\Phi)$, $1+(r_B^5-r_h^5)/[L^2(r_B^3-r_h^3)]$
increases with $r_h$ since
\begin{equation}
\frac{\partial}{\partial r_h}
\left(1+\frac{r_B^5-r_h^5}{L^2(r_B^3-r_h^3)}\right)
=\frac{r_h^2\chi}{L^2r_B}>0,
\end{equation}
while $1-(1-\frac32\Phi^2)r_h^3/r_B^3$ decreases for
$\Phi^2<2/3$. Both expressions therefore increase
strictly from zero. Along the triple line, wherever the two black holes
are distinct, $r_{h,2}<r_{h,4}$ implies $0<S_2<S_4$, $0<P_2<P_4$ and
$0<Q_2<Q_4$. Thermal AdS has $S=P=Q=0$, so \eqref{eq:clap} gives
negative slopes for all three coexistence curves in both slices near
each such triple point.
\begin{table}[!htbp]
\caption{Special points of the $d=6$ phase diagram. Primes denote
derivatives with respect to $r_h$ at fixed $(V,\Phi)$. Where two
values of $r_h/r_B$ are given, they refer to branches 2 and 4.}
\label{tab:points}
\begin{ruledtabular}
\begin{tabular}{llcccc}
Point & Conditions & $\Phi^2$ & $V/L^4$ & $TL$ & $r_h/r_B$\\
\hline
\hyperref[derivation:quartic]{Lower end of critical line} & $T'=T''=T'''=0$ & 0.61154 & 0.17376 & 0.042955 & 0.695\\
\hyperref[derivation:critical-endpoint]{Critical endpoint} & Eq.~\eqref{eq:critcond}, $W=0$ & 0.61759 & 0.13862 & 0.039263 & 0.858\\
\hyperref[derivation:triple-wall]{Wall end of triple line} & $W_2=W_4=0$, $T_2=T_B$, $r_{h,4}\to r_B$ & 0.61882 & 0.13168 & 0.038558 & 0.734, 1\\
\hyperref[derivation:critical-wall]{Wall end of critical line} & Eq.~\eqref{eq:D} & 0.62640 & 0.096012 & 0.033385 & 1\\
\hline
\hyperref[derivation:triple-figure]{Triple point in Fig.~\ref*{fig:3Dplot}, right slice} & $W_2=W_4=0$, $T_2=T_4$ & 0.6183 & 0.13458 & 0.038856 & 0.762, 0.964\\
\hyperref[derivation:critical-figure]{Critical point in Fig.~\ref*{fig:3Dplot}, right slice} & Eq.~\eqref{eq:critcond}, $W<0$ & 0.6183 & 0.13482 & 0.038807 & 0.870\\
\end{tabular}
\end{ruledtabular}
\end{table}

\clearpage
\section{Local thermodynamic stability at fixed cavity area}
\label{app:stability}

\textit{Coupled entropy and charge fluctuations.}
At fixed $(T,V,\Phi)$, a solution is locally stable if it is a local
minimum of $E-TS-\Phi Q$, with $T$ and $\Phi$ held at their wall values,
under variations of $S$ and $Q$. At a non-degenerate stationary point
this is equivalent to positive definiteness of the Hessian of $E(S,V,Q)$
in $(S,Q)$. Using the Maxwell relation
$(\partial T/\partial Q)_{S,V}=(\partial\Phi/\partial S)_{Q,V}$
and the chain rule, we can factorise the determinant as
\begin{equation}
\det\!\left[\frac{\partial(T,\Phi)}{\partial(S,Q)}\right]_V
=\left(\frac{\partial\Phi}{\partial Q}\right)_{S,V}
 \left(\frac{\partial T}{\partial S}\right)_{\Phi,V}.
\end{equation}
Thus we need both the charge derivative and the temperature derivative
on the right to be positive.

\textit{Positivity of the charge response.}
At fixed $(S,V)$ the radii are fixed, and $q$
enters \eqref{eq:PhiQ} both explicitly and through
$f(r_B)=f(r_B)|_{q=0}-q^2r_B^{3-d}\big(r_h^{3-d}-r_B^{3-d}\big)$, where
$f(r_B)|_{q=0}=1+r_B^2/L^2-(r_h/r_B)^{d-3}(1+r_h^2/L^2)$.
Differentiating with respect to $q$ gives
\begin{equation}\label{eq:charge-stability}
\left(\frac{\partial\Phi}{\partial Q}\right)_{S,V}=\frac{8\pi G}{(d-2)\Omega_{d-2}\lambda^2}\,\frac{\big(r_h^{3-d}-r_B^{3-d}\big)\,f(r_B)|_{q=0}}{f(r_B)^{3/2}}>0 ,
\end{equation}
since both factors in the numerator are positive for $0<r_h<r_B$.

\textit{Stability of branches~2 and~4.}
Away from degeneracies, local stability reduces to $(\partial T/\partial S)_{\Phi,V}>0$, and since $C_{V,\Phi}=T(\partial S/\partial T)_{V,\Phi}$, at positive temperature this is equivalent to $C_{V,\Phi}>0$. Since $S$ increases with $r_h$,
$C_{V,\Phi}=T\,(\partial S/\partial r_h)/(\partial T/\partial r_h)$ has
the sign of $\partial T/\partial r_h$ at fixed $(V,\Phi)$. With the
turning points ordered as minimum, maximum, minimum, $T$ decreases with
$r_h$ on branches~1 and~3 and increases on branches~2 and~4. Hence
$C_{V,\Phi}<0$ on branches~1 and~3, which are unstable, and
$C_{V,\Phi}>0$ on branches~2 and~4, which are locally stable.
At a
critical point $\partial T/\partial r_h=0$, so
$(\partial T/\partial S)_{\Phi,V}$ vanishes and stability is decided at
higher order in $S$, as in Appendix~\ref{app:exponents}.

\section{Critical exponents of black hole coexistence}
\label{app:exponents}

We determine the critical exponents at an ordinary critical point
where branches~2 and~4 merge in $d=6$. At fixed~$\Phi$, let
$(S_c,V_c,T_c)$ denote the critical solution and $T_0$ the imposed
wall temperature. The order parameter is $S-S_c$, the thermal
scaling field is $V-V_c$ and the ordering field is $T_0-T(S_c,V)$.
In terms of these fields, the critical exponents are defined by
\begin{align}
W_{\rm sing} &\propto |V-V_c|^{2-\alpha}
\qquad\text{at zero ordering field},\\
S_4-S_2 &\propto |V-V_c|^\beta
\quad\qquad\text{along coexistence},\\
\left(\frac{\partial S}{\partial T_0}\right)_{V,\Phi}
&\propto |V-V_c|^{-\gamma}
\,\,\,\qquad\text{at zero ordering field},\\
|T_0-T_c| &\propto |S-S_c|^\delta
\quad \,\,\qquad\text{at $V=V_c$},
\end{align}
where $W_{\rm sing}$ denotes the singular part of the grand
potential.
We find the mean-field values
\begin{equation}
{\alpha=0,\qquad \beta=\tfrac12,\qquad
\gamma=1,\qquad \delta=3}\,.
\end{equation}
The same exponents are obtained at fixed $V$, with
$\Phi-\Phi_c$ playing the role of the thermal scaling field.
Since varying $T_0$ at fixed $(V,\Phi)$ changes the ordering
field, the heat capacity $C_{V,\Phi}$ diverges even though
$\alpha=0$.

\appsection{Landau expansion at fixed potential}

We derive these results by expanding the grand
potential in the entropy, as in Landau
theory~\cite{Kubiznak:2012wp}.
Since $S$ increases with $r_h$,
\eqref{eq:critcond} implies
$\partial_ST=\partial_S^2T=0$ and
$\partial_S^3T=T'''/(\partial_{r_h}S)^3>0$ at the critical
point, with derivatives taken at fixed $(V,\Phi)$.
The equilibrium condition $T(S,V)=T_0$ therefore expands as
\begin{equation}\label{eq:critical-expansion}
T_0-T(S_c,V)=
\partial_V\partial_ST\,(V-V_c)(S-S_c)
+\tfrac16\,\partial_S^3T\,(S-S_c)^3+\dots ,
\end{equation}
with the derivatives evaluated at the critical point.
With the charge fixed by $\Phi$, the grand potential
$E-\Phi Q-T_0S$ of Appendix~\ref{app:stability} has
$S$-derivative $T(S,V)-T_0$.
Integrating \eqref{eq:critical-expansion} then gives, up to
terms independent of $S$
and to leading order in the critical scaling
regime,
\begin{equation}
E-\Phi Q-T_0S=-\big[T_0-T(S_c,V)\big](S-S_c) +\tfrac12\,\partial_V\partial_ST\,(V-V_c)(S-S_c)^2 +\tfrac1{24}\,\partial_S^3T\,(S-S_c)^4 .
\end{equation}
This is the Landau form with the order
parameter and scaling fields identified above. The quartic
coefficient is positive, while the quadratic coefficient
changes sign linearly at $V=V_c$, provided that
$\partial_V\partial_ST\neq0$.

\appsection{Critical exponents and heat capacity}

\textit{Entropy gap and coexistence temperature.}
For vanishing ordering field and
$\partial_V\partial_ST\,(V-V_c)<0$, this quartic has two
minima (the black holes on branches~2 and~4) separated by a
maximum on branch~3.
Restoring the terms independent of $S$, its
value at each minimum gives, to leading order, the grand
potential $W$ of that black hole, so the two coexist where
the minima are equally deep.
The quartic is symmetric at $T_0=T(S_c,V)$.
Since $S-S_c$ scales as $|V-V_c|^{1/2}$ at its two minima,
the leading omitted terms in the potential are of order
$|V-V_c|^{5/2}$. Dividing the resulting difference in depth
by the entropy gap gives the shift of the coexistence
temperature. Thus
\begin{equation}
T_0-T(S_c,V)=O\big((V-V_c)^2\big),\qquad
S_4-S_2\simeq 2\sqrt{-\frac{6\,\partial_V\partial_ST}
{\partial_S^3T}(V-V_c)}\,.
\end{equation}

This gives $\beta=1/2$, and the horizon-radius gap has the
same exponent.

\textit{Susceptibility and critical scaling.}
The inverse susceptibility
$(\partial T_0/\partial S)_{V,\Phi}$ at the
minima along the zero-field direction scales as $|V-V_c|$
on either side, giving $\gamma=1$, and at $V=V_c$,
$T_0-T_c\propto(S-S_c)^3$ gives $\delta=3$.

\textit{Singular part of the grand potential.}
At $T_0=T(S_c,V)$ the minimum of this quartic is zero on the
one-phase side and
$-\tfrac32(\partial_V\partial_ST)^2(V-V_c)^2/\partial_S^3T$
on the two-phase side. The grand potential and its first
derivative in $V$ are therefore continuous at $V_c$, while
its second derivative jumps by a finite amount, which gives
$\alpha=0$ along this direction.

\textit{Heat capacity at fixed volume and potential.}
The exponent $\alpha$ describes the response
along the thermal scaling direction $V-V_c$. Varying $T_0$
at fixed $(V,\Phi)$ instead changes the ordering field.
The heat capacity
$C_{V,\Phi}=T_0(\partial S/\partial T_0)_{V,\Phi}$ is
therefore $T_0$ times the susceptibility,
and the two approaches to criticality give
\begin{equation}
C_{V,\Phi}\propto
\begin{cases}
|V-V_c|^{-1} & \text{along black hole coexistence},\\
|T_0-T_c|^{-2/3} & \text{at $V=V_c$}.
\end{cases}
\end{equation}

\textit{Validity of the Landau expansion.}
At fixed $V$ the same argument applies with $\Phi-\Phi_c$ in
place of $V-V_c$ and ordering field $T_0-T(S_c,V,\Phi)$.
In either slice the quadratic coefficient must change sign
linearly. We solve the two equalities in \eqref{eq:critcond}
numerically for $V$ and $\Phi$ as functions of $r_h/r_B$.
Along the interior of the equilibrium critical line we find
\begin{equation}
\partial_S^3T>0,\qquad
\partial_V\partial_ST>0,\qquad
\partial_\Phi\partial_ST>0 .
\end{equation}
Thus the two black holes coexist locally on the $V<V_c$ side
at fixed $\Phi$ and on the $\Phi<\Phi_c$ side at fixed $V$,
as in Figs.~\ref{fig:3Dplot} and~\ref{fig:phases}.

These exponents describe ordinary interior critical points.
At the critical endpoint the expansion still describes the
black hole sector, but the equilibrium minimum also involves
thermal AdS at $W=0$. At the wall end \eqref{eq:D}, the bound
$S<V/(4G)$ restricts the expansion to one side at fixed
critical data. At the lower end of the full critical line,
$\partial_S^3T=0$ and the quartic approximation breaks down.
This point lies outside the equilibrium phase diagram.

 \end{widetext}

\clearpage

\end{document}